%% file: main.tex
\documentclass[twocolumn]{fairmeta}

\input{macros}
\usepackage{needspace}
\usepackage{adjustbox}
\usepackage{flushend} 
\let\cite\citep 
\defcitealias{meta2026mtia}{MTIA, 2026} 

\title{What Survives Preemption? Validating LLM Post-Training Recovery Across Accelerators}

\author[1,*]{Loki~Chen}
\author[1]{Li~Han}
\author[1]{Tianyi~Chen}
\author[1]{Gregory~B.~Rehm}
\author[1]{Hongye~Xie}
\author[1]{Song~Yang}
\author[1]{Mingfu~Liang}
\author[1]{Tej~Choudhary}
\author[1]{Xi~Liu}

\affiliation[1]{Meta AI}
\contribution[*]{Corresponding author}

\abstract{\input{sections/abstract}}

\date{\today}
\correspondence{Loki Chen at \email{dengcchi@meta.com}}

\begin{document}

\maketitle

\input{sections/intro}
\input{sections/background}
\input{sections/design}
\input{sections/impl}
\input{sections/eval}
\input{sections/limits}
\input{sections/related}
\Needspace{8\baselineskip}
\input{sections/conclusion}
\label{endofbody}

\bibliographystyle{assets/plainnat}
\bibliography{refs}

\clearpage
\appendix
\input{appendix}

\end{document}

%% file: macros.tex
\usepackage{amsmath}
\usepackage{graphicx}
\usepackage{booktabs,array}
\usepackage{xspace}
\usepackage{etoolbox}
\graphicspath{{figures/}}
\newcolumntype{L}[1]{>{\raggedright\arraybackslash}p{#1}}

\titleformat*{\section}{\Large\sffamily\bfseries\raggedright}
\titleformat*{\subsection}{\large\sffamily\bfseries\raggedright}
\titleformat*{\subsubsection}{\normalsize\sffamily\bfseries\raggedright}
\titlespacing*{\section}{0pt}{2.2ex plus .6ex minus .3ex}{1ex plus .2ex}
\titlespacing*{\subsection}{0pt}{1.8ex plus .5ex minus .3ex}{.6ex plus .2ex}
\titlespacing*{\subsubsection}{0pt}{1.4ex plus .4ex minus .2ex}{.4ex plus .1ex}
\titlespacing*{\paragraph}{0pt}{.6ex plus .3ex minus .2ex}{.6em plus .5em minus .1em}
\usepackage{enumitem}
\setlist[itemize]{leftmargin=1.2em,labelsep=.5em,topsep=2pt,itemsep=2pt,parsep=0pt,partopsep=0pt}
\microtypesetup{stretch=40,shrink=40}
\DeclareFontFamily{T1}{optimistic}{\fontdimen4\font=.3\fontdimen2\font}

\AtBeginDocument{%
  \lefthyphenmin=2\relax
  \righthyphenmin=3\relax
  \frenchspacing}

\newcommand{\accelx}{MTIA\xspace}
\newcommand{\checkpointstore}{Manifold\xspace}

\expandafter\def\expandafter\UrlBreaks\expandafter{\UrlBreaks
  \do\a\do\b\do\c\do\d\do\e\do\f\do\g\do\h\do\i\do\j\do\k\do\l\do\m\do\n\do\o\do\p\do\q
  \do\r\do\s\do\t\do\u\do\v\do\w\do\x\do\y\do\z\do\A\do\B\do\C\do\D\do\E\do\F\do\G\do\H
  \do\I\do\J\do\K\do\L\do\M\do\N\do\O\do\P\do\Q\do\R\do\S\do\T\do\U\do\V\do\W\do\X\do\Y
  \do\Z\do\0\do\1\do\2\do\3\do\4\do\5\do\6\do\7\do\8\do\9}

%% file: sections/abstract.tex
A preempted LLM post-training job can wait minutes for GPUs
while another pool has capacity. A checkpoint may load on the available hardware even if the learner
cannot tell which saved responses and teacher scores belong in its next update.
We present NextUpdate, a system that validates which trainer state and
in-flight work a learner can reuse in supervised fine-tuning (SFT),
reinforcement learning with GRPO, and on-policy distillation.
Its two-queue scheduler compares the work candidate victims could
preserve, then revisits placement as pools offer capacity. An optional allocation rule
checks whether the offered devices can sustain the job's original warm
training rate. We evaluate NextUpdate on NVIDIA A100, H100
and GB200 GPUs, AMD MI350X, Google TPU~v7 and MTIA Iris, with models
up to 35B parameters. SFT met its quality targets on all four
accelerator families. In five matched SFT restarts, one MI350X sustained
$1.40$--$1.71\times$ the warm rate of one H100. In four paired H100
restarts, reusing completed rollouts shortened the mean time to train
on all 64 outstanding groups by 28\% relative to regeneration on the
same engine. In three five-minute SFT trials with inputs prestaged and
the home GPU unavailable for the first half, moving completed 48 updates versus 16 by waiting in each trial.

%% file: sections/intro.tex
\section{Introduction}
\label{s:intro}

\begin{figure}[t]
  \centering
  \includegraphics[width=\columnwidth]{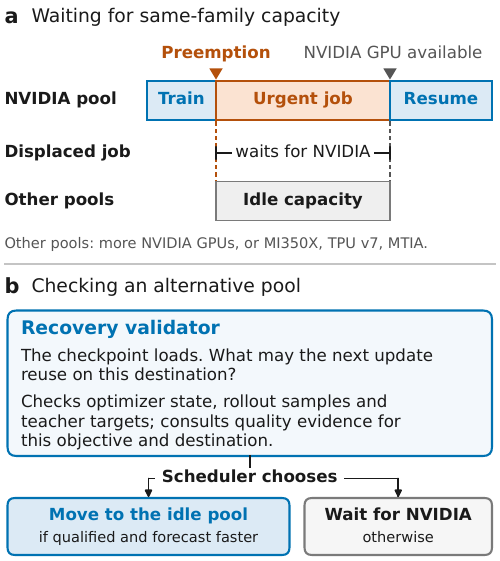}
  \caption{After preemption, a job can (a)~wait for its original
  accelerator family or (b)~move to another pool. NextUpdate checks what
  work the destination can reuse before comparing the two paths.}
  \label{fig:motivation}
\end{figure}

When an urgent job claims the GPUs occupied by an LLM post-training job,
the displaced job can wait for its original pool or resume elsewhere.
Another generation of NVIDIA GPUs may become available first, or an AMD
pool may already be idle (Figure~\ref{fig:motivation}a). Waiting delays
training. Moving takes time to stage the checkpoint and repeat work the
destination cannot reuse. The scheduler needs to know how much of that
work has survived the interruption.

Weights and optimizer state can already move between accelerator
families~\cite{venigalla2023mosaic,adams2023levanterhardware}. What else
must survive depends on how the job constructs its next update. In
supervised fine-tuning (SFT), the saved data position identifies the next
labeled batch. In group relative policy optimization (GRPO), the
reinforcement learning algorithm we study, one response to a prompt may
be complete while others in its group are still being
generated~\cite{shao2024deepseekmath}. In on-policy distillation (OPD),
the student samples its own responses, and a teacher may already have
scored tokens the student has yet to train on~\cite{lu2025onpolicy}.

In one of our OPD runs, a teacher on AMD MI350X had scored 256 responses when the student
was interrupted. The student had already trained on 128 of them. On its
new H100 allocation, replaying the entire batch would use the first half
twice. Discarding the batch would send the second half back to the
teacher. Our recovery system, NextUpdate, matched the unused scores to their original inputs.
The next H100 update consumed exactly the remaining 128 responses without
another teacher call. In a separate study, six native distillation runs moved a Qwen3-0.6B student from H100
to \accelx{}. Each reused scores from its Qwen3-1.7B teacher without
rescoring before the first update. At update~80, their pooled accuracy met the
prespecified 1.5-percentage-point noninferiority margin relative to
uninterrupted H100 training.

NextUpdate records what the learner has committed and what its workers have
produced for later updates. Its recovery contract specifies what must
match at the destination. For a reinforcement learning response, this
includes the prompt, sampling group and policy that produced it. For a
distillation target, it includes the teacher and the token prefix it scored.
The validator uses these bindings and the learner's consumption history
to decide which work can be reused, regenerated or rescored. For a job with a quality target, it also checks whether the route
has met that target in comparisons with uninterrupted training.
We test rollout recovery in three RL frameworks, veRL~\cite{sheng2025hybridflow},
Miles~\cite{radixark2026miles} and OpenRLHF~\cite{hu2025openrlhf}, by tracing which saved responses reach a learner update after
a checkpoint restart.

The scheduler maintains an urgent queue and a queue for jobs waiting
for capacity. At eviction it compares the progress each candidate could
preserve. When capacity is offered, it compares moving with waiting to
reach the same committed update (Figure~\ref{fig:motivation}b).
Sia uses goodput profiles to resize and migrate running jobs, and
SpotGPU uses checkpoint age and GPU count to estimate the impact of
eviction~\cite{jayaram_subramanya2023sia,li2026spotgpu}. CadenceRL chooses
which rollout trajectory leaves a worker and binds it to a destination
later~\cite{li2026cadencerl}. NextUpdate makes its decision for a whole
training job and can size its recovery allocation against the source rate.

We make four contributions.
\begin{itemize}
\item \textbf{A recovery contract across accelerator families.}
Kiln checks exact restarts on a matching backend, and CadenceRL moves
in-flight trajectories across accelerator types~\cite{florenzano2026kiln,li2026cadencerl}.
To our knowledge, this is the first hardware study of preemption recovery
across four accelerator families to cover SFT, GRPO, and OPD while
tracing which saved work enters resumed learner updates.
Seven of twelve objective--destination pairs met the original criteria,
including SFT on all four families. For H100 transfers to AMD MI350X,
Google TPU~v7 and \accelx{}, each route's mean held-out loss was within
0.0003 nats per token of uninterrupted training. In a native Qwen3-8B SFT run on GSM8K, the job moved from three
H100s to three MI350Xs at update~256. Both
NextUpdate and the native adapter reached update~512 within the held-out
loss tolerance of uninterrupted H100 training.
\item \textbf{Validation of in-flight training work.}
To our knowledge, this is the first study of cross-family recovery to
trace saved GRPO responses and on-policy distillation targets into learner updates on another family. On native GRPO, MI350X learners consumed every saved response in the reuse arms (32 per H100 cut). On native OPD, the H100 learner consumed 128 targets scored on MI350X.
Across two veRL~0.9.1 restarts, NextUpdate retained all 107 completed
responses in unfinished groups. Stock retained none. In Miles~0.2.0,
the learner reused saved responses, but regenerating other responses in
the same group changed the GRPO advantages assigned to some of them.
In four paired
OpenRLHF~0.11.2 restarts of Qwen3-0.6B on H100, reuse reduced the mean
time to consume all 64 outstanding groups from 121.7 to 87.2 seconds
relative to regeneration on the same engine. With the Qwen3.5-35B-A3B
mixture-of-experts model on DAPO-Math-Unique-17k, MI350X and TPU~v7
each continued the same 64 interrupted GRPO trajectories from
H100-generated prefixes.
On both routes, the H100 learner then committed an update that recorded every source prefix segment.
\item \textbf{Recovery-aware preemption and placement.}
Among the systems we surveyed, NextUpdate is the first post-training
scheduler design to ask what a learner could reuse at each destination
when choosing which training job to preempt, then revisit where that job
should resume when capacity is offered. The matched online victim
comparisons tied. Given the registered capacity offers and a fixed
victim, the forecast correctly classified all eight scored H100/\accelx pairs out of ten
planned. In three controlled SFT runs, inputs were
prestaged on MI350X and the home H100 was unavailable for the first
150 seconds. Within 300 seconds of preemption, each run completed 48
updates by moving and 16 by waiting.
\item \textbf{Sizing a recovery allocation.}
An optional policy selects the smallest eligible device group measured to
sustain the source job's warm training rate for its workload. In five
archived SFT runs, we compared a one-MI350X restart with a one-H100
restart from the same checkpoint in each pair. All five MI350X restarts met the rate target at $1.40$--$1.71\times$ the H100 rate. A later same-cut run met its prospectively selected one-card target. In a separate fresh-start check, one GB200 exceeded the 4B H100 rate on OpenMathInstruct-2 and fell below it on GSM8K, as the workload-specific rule predicted.
\end{itemize}

%% file: sections/background.tex
\section{Background and Motivation}
\label{s:background}

\subsection{The Tradeoff of Waiting for the Original Pool}

Cluster managers reclaim devices from low-priority jobs to admit urgent
work~\cite{verma2015borg}. A displaced job needs a new allocation large
enough to run it. A six-month study of 155,410 GPUs found free devices
spread across nodes and allocations that lacked the CPUs or network
locality a job needed~\cite{li2026spotgpu}. A different accelerator pool
may be able to grant the whole request sooner. MAST places training jobs and their data across regions to use spare capacity~\cite{choudhury2024mast}. Part of that head start
can disappear while the job transfers its checkpoint or repeats work at
the destination.

Training state can already cross vendor boundaries. MosaicML alternated
between A100 and MI250 GPUs every 200 batches in a single MPT-1B
run~\cite{venigalla2023mosaic}. Levanter documents a GPU-to-TPU restart
that restores optimizer state~\cite{adams2023levanterhardware}. Kiln places post-training checkpoint boundaries after an optimizer step in
SFT, an optimizer group in GRPO, or a settled candidate in
OPD~\cite{florenzano2026kiln}. Preemption can come between
two such boundaries. The work lost on restart then depends on what the
workers have produced since the last update and what the learner can
still use.

\subsection{What Survives Between Updates?}
\label{s:background-survives}

\begin{figure}[t]
  \centering
  \includegraphics[width=\columnwidth]{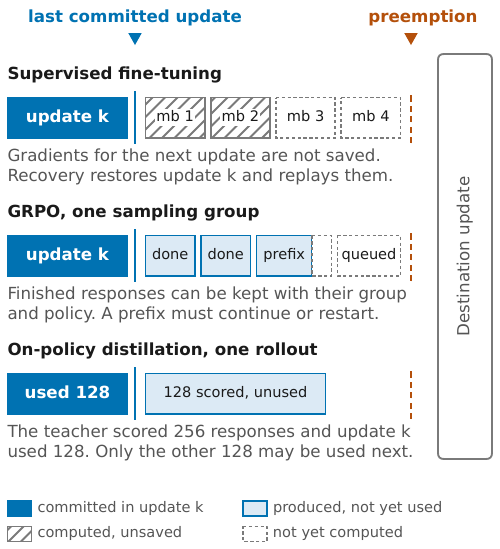}
  \caption{Three jobs interrupted after optimizer update $k$. Solid blocks
  show committed work, tinted blocks show work awaiting consumption,
  and hatched or dashed blocks show unfinished or unsaved work. The OPD
  row depicts a measured handoff from MI350X to H100 (mb denotes a
  microbatch).}
  \label{fig:cuts}
\end{figure}

\textbf{Supervised fine-tuning.}
An offline SFT job reads labeled examples in a known order. After a cut
during gradient accumulation, it can restore its last committed update
and reread the intervening microbatches~\cite{mohan2021checkfreq}. The
weights, optimizer moments, learning-rate schedule, and data cursor must
all refer to that update. A cursor from an earlier checkpoint would
silently repeat examples.

\textbf{Group relative policy optimization.}
A GRPO job samples several responses per prompt and uses their rewards
to compute an advantage for each response \cite{shao2024deepseekmath}.
At a cut, one sample may be complete while a sibling consists of only a
prefix. Reusing the complete response requires matching it to a prompt
occurrence, a sampling slot and the policy that generated it. The
unfinished response can continue if the destination can extend the saved
prefix. Generating a replacement sibling can change the advantage of
even a response whose tokens survive intact.

\textbf{On-policy distillation.}
The student samples responses, a teacher scores tokens conditional on
their prefixes, and the student later trains on those scores~\cite{agarwal2024gkd,lu2025onpolicy}.
The three stages need not reach a checkpoint together.
Figure~\ref{fig:cuts} shows the distinction in the MI350X-to-H100 handoff.
All 256 responses had teacher scores at the cut. The student had already
trained on 128. The H100 learner consumed the other 128 in its next
update without rescoring. Reconstructing that minibatch required two records. One bound each
score to its teacher and prefix. The other identified which responses
the student had already used.

\subsection{What Current Systems Recover}
\label{s:background-gaps}

Schedulers already account for the time a restart takes. Sia estimates a
job's goodput at different GPU types and counts and down-weights allocations
that require a restart~\cite{jayaram_subramanya2023sia}. SpotGPU uses
allocated GPUs and time since the last checkpoint to estimate the impact of
eviction~\cite{li2026spotgpu}. Parcae anticipates changes in capacity and adjusts training parallelism before preemption~\cite{duan2024parcae}. Two jobs can match on both quantities, yet
only one may have responses waiting that a learner on the offered
devices can use.

Rollout systems preserve several forms of in-flight work. AReaL-Hex
places rollout and training stages on different GPU types~\cite{yan2025arealhex}. HetRL plans the placement of RL computations across GPUs with different speeds and network links~\cite{he2026hetrl}.
RLBoost resumes requests on preemptible workers~\cite{wu2026rlboost}.
Pacemaker uses group progress to select rollouts for migration when
capacity is reclaimed~\cite{qu2026pacemaker}. CadenceRL moves unfinished
trajectories among heterogeneous rollout workers to balance decode
throughput and latency~\cite{li2026cadencerl}. Recovering the learner
adds a further obligation. It must determine which of those results
belong to its next update and which it has already consumed.

We observed the consequence in a GRPO restart on H100 using the optional
veRL~0.9.1 debugging cache. The learner committed an update and met
the run's five-percentage-point held-out accuracy tolerance. Of the
320 responses it consumed, 257 belonged to a different dataset row or
sampling session (\S\ref{s:eval-consume}). A quality test alone could
therefore admit this replay. Comparing recovery paths requires both a
record of the work the learner may consume and, for jobs with a quality
target, evidence that training on the proposed route meets that target.

%% file: sections/design.tex
\section{Recovery Abstraction and System Design}
\label{s:recovery-design}

NextUpdate makes two decisions. When an urgent job needs devices, which
running job can give them up with the least rework? When another pool offers capacity, should
the displaced job move or wait? Both decisions depend on what training
work the learner can still use after a restart.

\begin{figure*}[t]
\centering
\includegraphics[width=\textwidth]{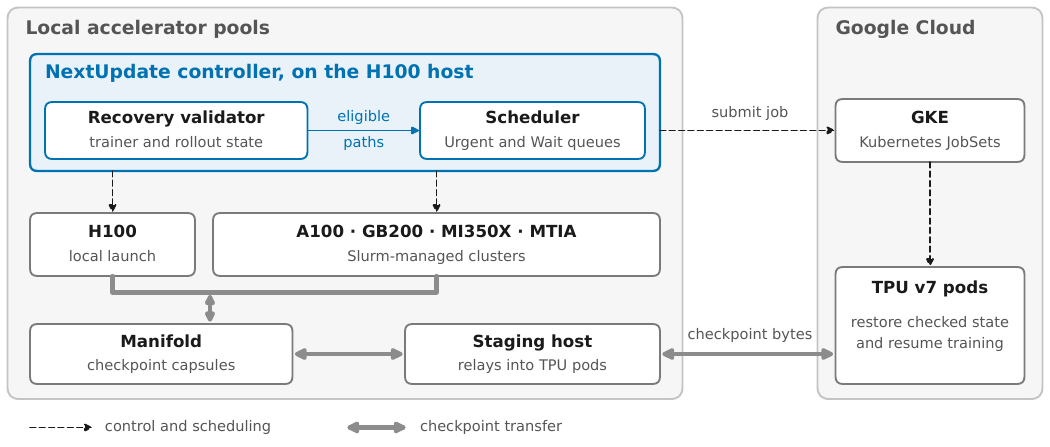}
\caption{NextUpdate Implementation. The controller checks which paths are
eligible. Destination workers check saved records as they use them.
Dashed lines carry offers and decisions. Thick grey lines
carry checkpoint capsules.}
\label{fig:nextupdate-design}
\end{figure*}

\subsection{The Recovery State Contract}
\label{s:recovery-contract}

At an interruption, the worker records a \emph{cut} consisting of the last durable
optimizer update and any subsequent work that can be identified.
Its \emph{capsule} contains the corresponding checkpoint and records,
or pinned references from which a worker can recover and check them.
The controller in Figure~\ref{fig:nextupdate-design} considers each
destination together with an action, such as restoring the checkpoint,
finishing a response, or rescoring a minibatch. To evaluate such a
path, the validator checks what the next consumer needs
(Table~\ref{tab:nextupdate-contract}).

\begin{table}[t]
\centering
\small
\caption{What the next consumer must match before it reuses each kind of
work at a cut. The first row applies to all three objectives.}
\label{tab:nextupdate-contract}
\setlength{\tabcolsep}{2pt}
\renewcommand{\arraystretch}{1.12}
\begin{tabular}{@{}p{.31\columnwidth}p{.66\columnwidth}@{}}
\toprule
\raggedright\textbf{Work at the cut} & \raggedright\textbf{What its next consumer must match}\tabularnewline
\midrule
\raggedright Committed update (SFT, GRPO, OPD) &
\raggedright The learner restores weights, optimizer moments and counters at the same update. The schedule and data cursor select the next step and input.\tabularnewline
\raggedright Finished GRPO sibling in an incomplete group &
\raggedright The trainer matches the prompt occurrence, group, sampling slot and generating policy. Behavior log-probabilities belong to that response.\tabularnewline
\raggedright Unfinished GRPO response &
\raggedright The rollout worker matches the request, generating policy and ordered prefix tokens before generating the suffix on the destination.\tabularnewline
\raggedright Scored OPD target awaiting a student update &
\raggedright The learner matches the teacher revision, rendered prefix, student tokens and pending minibatch to the scoring record.\tabularnewline
\bottomrule
\end{tabular}
\end{table}

The capsule also records which occurrences the learner has consumed.
Two responses may have identical prompt text and still belong to
different sampling slots. Counting saved responses would miss both a
duplicate in one slot and a missing response in another.

\subsection{Validating Recovery Actions}
\label{s:recovery-validation}

The validator admits an action when three conditions hold. First, the
required state is present and agrees with its manifest. Second, the
saved work matches the requests and consumption history of the next
worker. Third, a job with a quality bound requires evidence for its proposed recovery route, objective and criterion. A shared destination alone cannot establish that bound. For job $j$ at cut $c$, the eligible paths at time $t$ are
\begin{equation}
\mathcal A_t(j,c)=\{(d,a)\mid P_t(j,c,d,a)\},
\label{eq:nextupdate-admit}
\end{equation}
where $P_t$ holds only when the available evidence establishes every
required condition. Section~\ref{s:eval-consume} traces admitted and refused work to its consumer (Table~\ref{t:consumer-checks}); Section~\ref{s:eval-coverage} reports the separate route-quality test (Table~\ref{t:matrix}).

For example, we rewound the data cursor in a copy of a real SFT checkpoint
from update~24 to~16 and recomputed its file checksums. The copy loaded.
In CPU replay the rate-only policy admitted it. The validator rejected it
because its update and digest disagreed with the recorded cut. The worker
subsequently resumed the authentic checkpoint on two H100s.

The unit of admission matters. A worker can keep the finished responses
in a verified group and submit the missing slots for generation.
A teacher mismatch can rule out target reuse while leaving rescoring
possible from the original student inputs and the required teacher.
When consumption history is missing, even a fresh response could train
the same occurrence twice. The worker must defer it or restore an earlier
checkpoint with a known boundary. Some bindings become observable only
when the destination forms its next request. The worker checks them
before use and records which saved items actually enter a committed
update.

\subsection{Recovery-Aware Preemption \mbox{and Placement}}
\label{s:recovery-scheduling}

Urgent and Wait are queues of job requests. An ordinary job enters
Wait on submission or after eviction. An urgent arrival can displace
a running job if a compatible allocation would otherwise be
unavailable. Pools report capacity separately, including the device type
and number available together.

\paragraph{At eviction.}
The scheduler excludes protected jobs, jobs at their interruption limit,
and victims that cannot release the requested devices in time.
For each remaining candidate, it can ask which checkpoint and pending
work a destination could recover. A save in progress counts only once
the worker confirms it. In the online veRL comparison the selectors
scored evicting either candidate or waiting in seconds and chose the
lowest score, using a fixed tie order. The greedy selector used phase
and checkpoint age. NextUpdate could additionally query the candidate's
recoverable work before choosing. Section~\ref{s:eval-sched} compares the online selectors (Table~\ref{t:eval-victim}) and separately varies the cap (Table~\ref{t:eviction-limit}). The displaced job returns
to Wait with its identity, queue age and the number of interruptions its cap still allows.

\paragraph{At a capacity offer.}
Both paths must reach the same endpoint, for example the durable commit
of optimizer update $m=24$. For each eligible path $p=(d,a)$, let
$\widehat W_t(d)$ be the estimated time until pool $d$ can grant the
entire requested device group. Let $\widehat K_t(p;m)$ be the estimated
seconds from that grant to commit $m$. The scheduler ranks the paths
with time estimates by their predicted elapsed time
\begin{equation}
\widehat T_t(p;m)=\widehat W_t(d)+\widehat K_t(p;m).
\label{eq:nextupdate-eta}
\end{equation}
$K$ comes from measurements for the workload, cut, device group and
warm state. It covers staging still on the critical path, loading and
validation, any required replay, and training through the target update.
Staging completed before the grant adds no post-grant delay. Reserved
device-seconds are accounted for separately. Section~\ref{s:eval-placement} measures the full interval; Table~\ref{t:eval-transfer} isolates staging on specific paths.

An offer that can be granted now sets $\widehat W_t(d)=0$ for that
allocation. Other pools' future grants are uncertain. The scheduler
recomputes the comparison as offers arrive. For home $h$ and an
alternate $d$, moving is predicted to finish the target update sooner if
\begin{equation}
\widehat W_t(h)-\widehat W_t(d)
>\widehat K_t(p_d;m)-\widehat K_t(p_h;m).
\label{eq:nextupdate-crossover}
\end{equation}
The alternate must make up any extra recovery and training time by
starting earlier. On the measured native OPD route, reaching update~24
after a grant was predicted to take about 125 seconds longer on \accelx than on H100.
With a 240-second head start, moving would save $240-125=115$ seconds.
With an 80-second head start, waiting would save $125-80=45$ seconds.
Table~\ref{t:placement} in Section~\ref{s:eval-placement} compares the frozen forecast with both measured choices at each scored offer.

\paragraph{Sizing the recovery allocation.}
A job may request its source training rate after recovery. For a candidate
device group $g$ and the source group $h$, let $G_w$ denote the warm rate of the entire group on workload $w$. The parity test is
\begin{equation}
  R_w(g)=G_w(g)/G_w(h)\ \geq\ 1 .
  \label{eq:nextupdate-parity}
\end{equation}
Within each family the controller chooses the smallest eligible, measured group that clears the test on every required repeat. Cold start still enters $K$. Table~\ref{t:gb-rate-classification} in Section~\ref{s:eval-sizing} evaluates the ratio on a same-cut restart and, separately, on two fresh starts.

%% file: sections/impl.tex
\section{Implementation}
\label{s:nextupdate-implementation}

The lead author designed the experiments and wrote the manuscript.
AI coding agents helped run the experiments and implement the controller,
recovery checks, and experiment drivers.

Three components handle a restart. The controller keeps the job's identity
and the cut from which it can resume. The site launcher obtains the
devices. The worker restores the checkpoint and checks pending work where
it will next be used. Keeping a record of that last step lets us trace a
response from its original request to the optimizer update that consumed it.

\subsection{Recovery Checks at the Worker}
\label{s:impl-worker-validation}

Our native trainers publish a capsule containing the payload, a manifest
of file and parameter digests, and a completion marker. The SFT loader
restores the optimizer moments, schedule and position in the training
data. The GRPO loader also restores unconsumed minibatches and the
behavior log-probabilities of their responses. For OPD, the capsule
binds each pending target to its teacher and token prefix. In the
MI350X-to-H100 OPD run, a CPU check admitted the capsule before dispatch.
The H100 learner restored the pending minibatch. A separate audit
matched the digest of the 128 targets it used at its first update to the
teacher's scoring record.

\paragraph{Framework adapters.}
We use framework-specific adapters at the point where each trainer
accepts rollout data. In synchronous veRL~0.9.1~\cite{verl2026}, the adapter uses the
release's checkpoint callback, custom sampler and agent-loop manager
without modifying veRL source. It checks which occurrences of each
prompt the trainer expects. In a live restart two batches had equal
sizes but different prompt multiplicities. The adapter rejected the
saved batch, and veRL generated fresh responses. In asynchronous veRL,
the adapter intercepts a partly finished group before redispatch and
matches saved responses to their prompt, policy and sampling slots.
It fills the slots that pass and requests the missing responses.

Our Miles~0.2.0 adapter reconstructs a sampling group from saved and newly
generated responses. In the subsequent audit we check the identity of each
reused response separately from its advantage, which depends on the
rewards in the resumed group. The
OpenRLHF~0.11.2 adapter~\cite{openrlhf2026release} compares the outstanding groups with the manifest.
When one of 64 groups had already committed, it rejected the batch
before consumption. All 63 valid groups also went to fallback.
Section~\ref{s:eval-consume} reports the decisions made by each adapter
during training. We also replay saved records on CPU to test additional
rules. We attribute each live decision to the adapter that enforced it.

For the 35B MoE runs, the destination rollout worker resumed generation
from the saved H100 prefix tokens. The H100 learner recorded each source
prefix segment at commit. Run manifests link the foreign suffixes to that update. We evaluate post-restart
quality separately against uninterrupted training where a quality
criterion was specified.

\subsection{Publishing and Staging Checkpoints}
\label{s:impl-checkpoint-staging}

A source worker writes its capsule to Manifold, a blob store~\cite{lacouture2022manifold}, and verifies the size and SHA-256 digest on readback. The destination checks its staged
copy against the manifest. For TPU pods on Google Kubernetes Engine
(GKE), a relay on the H100 host streams byte ranges into the pod and
checks each range by digest. On the measured H100-to-TPU SFT path,
relaying a 7.15\,GB capsule into an already running pod took 2,288\,s
of the 2,801\,s from eviction to the first new update. This clock
excludes pod provisioning.

The worker can load and re-export a checkpoint before advancing the
optimizer. We time this check separately from the subsequent training
process, which imports the trainer, restores state, compiles if necessary
and commits the next update. Equation~\ref{eq:nextupdate-eta} counts the
staging still on each path's critical path. We identify trials with
prestaged inputs so that their timing can be interpreted separately from
a transfer that starts after eviction.

\subsection{From Job Requests to Accelerator Grants}
\label{s:impl-job-dispatch}

Job arrivals and capacity offers enter the H100 controller separately.
H100 jobs run locally. The other in-house pools use Slurm~\cite{yoo2003slurm}
or workers that claim tasks under a time-limited reservation. TPU allocations use Kubernetes
JobSets on GKE. Experiment drivers and an orchestration agent coordinated
launches on these pools. The decision record identifies the policy that
made a choice, while the worker receipt records the allocation that ran.
In one live requeue the controller displaced the sole eligible H100 SFT
job. An MI350X worker committed its next update, and the job later
returned to H100.

\subsection{Goodput-Aware Sizing and Placement}
\label{s:impl-goodput-placement}

At admission, a job can request rate matching with the option
\texttt{-{}-allocation-\allowbreak{}policy goodput-parity}. For each pool offering capacity, the controller
looks up the profile for the source allocation, workload and destination pool and shape. The profile supplies the quality and admission status for that combination. Every required repeat must pass the source-rate test in Equation~\ref{eq:nextupdate-parity}. The layout must also fit the job's batch and sharding
requirements, have room after protected reservations, and meet the job's admission and quality requirements. Timing-only profiles are
available for inspection. Among the qualifying layouts in each pool,
the controller selects the smallest tested device group.

It then compares those groups with waiting at home on time to the same
committed update. A tie favors home. If a group is selected, the driver
records the request before submitting it. Before starting the worker it
verifies the entire grant, including topology, readiness of all roles,
and whether the cut is still admissible. Stable request and launch IDs
let it reconcile a lost acknowledgment without starting the job twice.
The reference implementation exercises this sequence with test backends
and reports recommendations for the real accelerator pools.

We exercised the sizing decision on hardware with a manually launched
worker. For a Qwen3-0.6B SFT job interrupted at update~64 on one H100,
the policy selected one MI350X before the request. The request carried
the decision ID, and the worker obtained a one-card allocation. The restart
delivered $2.09\times$ the warm rate of the same-cut H100 restart
(\S\ref{s:eval-sizing}).

%% file: sections/eval.tex
\section{Evaluation}\label{s:eval}
We trace saved work into the learner and compare recovery with uninterrupted training. We then test three scheduling decisions: whether to move, how many devices to request, and which job to interrupt.

\subsection{Experimental Setup}\label{s:eval-setup}

\paragraph{Pools and workloads.}
H100 jobs run beside the controller; the other in-house pools use Slurm or reserved workers. TPU~v7 slices run as JobSets on GKE with Kueue~\cite{kueue}. Our MTIA pool uses Iris devices~\citepalias{meta2026mtia}. The native trainers use PyTorch~\cite{paszke2019pytorch} and separate TPU ports. Unless indicated, experiments use Qwen3-0.6B~\cite{yang2025qwen3} and GSM8K~\cite{cobbe2021gsm8k} (Table~\ref{t:setup}). Early SFT pilots also used SNLI~\cite{bowman2015snli} and Dolly~\cite{databricks2023dolly}.
\begin{table}[t]
\centering\small
\caption{Workloads used for recovery and timing. Dense models are from the Qwen3 family. Other datasets and diagnostics are listed in the supplement.}
\label{t:setup}
\setlength{\tabcolsep}{2pt}
\begin{tabular}{@{}L{.25\columnwidth}L{.71\columnwidth}@{}}
\toprule
Workload & Data, model and role\\\midrule
SFT & GSM8K, OpenMathInstruct-2~\cite{toshniwal2025openmath} and SWE-Gym demonstrations~\cite{pan2025swegym} for rate comparisons (0.6B--8B); 32B local optimizer restart.\\
GRPO & GSM8K for native, veRL and Miles restarts; DAPO-Math-Unique-17k for 35B MoE continuation.\\
Buffered RL & GSM8K, 0.6B, OpenRLHF restart timing.\\
OPD & GSM8K, 0.6B student, teacher 1.7B or 8B; native and veRL recovery.\\
\bottomrule\end{tabular}
\end{table}

\input{sections/eval_transfer}
\paragraph{Transfer paths and comparisons.}
Table~\ref{t:eval-transfer} times checkpoint transfers within the datacenter and to TPU pods. Stock comparisons follow each trainer's checkpoint path. Timing ablations complete the same outstanding work; quality comparisons use same-seed uninterrupted training.

\subsection{Recovering In-Flight Work}\label{s:eval-consume}
\subsubsection{Recovering Partial Rollouts}
\begin{table}[t]\centering\small
\caption{Actions taken on saved work. The first veRL and Miles rows report the two cut layouts separately. Counts follow the learner records over the indicated window.}
\label{t:consumer-checks}
\setlength{\tabcolsep}{2pt}
\begin{tabular}{@{}L{.29\columnwidth}L{.67\columnwidth}@{}}
\toprule
Work at the cut & Action and observed consumption\\\midrule
veRL siblings & Retained 65/65 and 42/42; consumed 28 and 11 at the first updates.\\
Miles siblings & Offline check matched all 58 and 44 consumed payloads with source counterparts.\\
Native OPD targets & H100 consumed 128/128 targets scored on MI350X at its first update.\\
veRL group mismatch & Refused 64 carried groups before injection; fresh generation reached update 5.\\
\bottomrule
\end{tabular}
\end{table}
\paragraph{Completed responses in unfinished groups.}
At the first H100 cut, after update~5, unfinished sampling groups contained 65 completed responses. At the second, after update~3, they contained 42. Neither stock asynchronous veRL~0.9.1 restart recovered a completed sibling. NextUpdate retained all 107. Tracing the responses by identity showed that the first resumed updates consumed 28 and 11, respectively (Equation~\ref{eq:nextupdate-admit}, Table~\ref{t:consumer-checks}). Across the two cuts, redispatches fell from 345 to 238. Timing was harder to interpret. One cut required a launch retry, and at the other the two arms reached their next commit within 1.6\,s.

Stock Miles~0.2.0 regenerated all 68 and 55 siblings at its two cuts. The original scorer counted 24 and 22 for NextUpdate. Correcting a reward-indexing error in CPU replay matched source bytes for 58/58 and 44/44 consumed responses with native counterparts. Ten and nine remained pending, with no later learner record. Regenerating other siblings changed 19/58 and 15/44 advantages. All agreed within $10^{-6}$ with normalization over the resumed groups.

\paragraph{Unfinished responses across families.}
We interrupted 64 trajectories at token~384 in one Qwen3.5-35B-A3B~\cite{qwen2026qwen35} GRPO lineage on DAPO-Math-Unique-17k~\cite{yu2025dapo}. MI350X and TPU~v7 each continued all 64 H100 prefixes. Routing can differ between rollout and training even on the same tokens, which motivates recording expert choices~\cite{ma2026r3}. Both fixed and group-wise expert routing produced an H100 commit on each route. Every commit records 256 source-prefix segment occurrences exactly once. Manifests link foreign suffixes to those commits, which lack suffix digests. One TPU input digest remains unexplained. The swapped-route control also passed the short quality test, and outcomes at the longer generation length varied by route.

\subsubsection{Recovering Work Awaiting a Learner Update}
\input{sections/plot_frontier}
Stock OpenRLHF~0.11.2 skipped the groups still waiting for the learner at restart. We therefore timed reuse against regeneration on the same engine. In each of four preregistered H100 comparisons, both arms resumed from the same checkpoint with 64 groups outstanding. One arm used the saved groups and the other generated replacements. Both consumed all 64 exactly once by update~6. Reuse cut the mean time from restart to commit from 121.7 to 87.2\,s (28\%). All four reductions exceeded the largest difference between identical arms, 0.76\,s (Figure~\ref{fig:eval-frontier}). In a post-run breakdown, the extra generation call accounted for 33.1 of the 34.5\,s mean difference. These runs did not measure held-out quality.

\paragraph{The same comparison across families.}
We interrupted three native Qwen3-0.6B GRPO jobs on H100 with rollout~11 in flight. Both paths restarted on one MI350X from the update-20 checkpoint. One reused the saved rollout, and the other regenerated it. In all seven arms, including one repeat, the learner consumed each of the 32 outstanding occurrences once, 16 at update~21 and 16 at update~22. From spawn to commit, reuse saved 27.3, 18.0 and 257.0\,s. Including each arm's own staging gave 3.9, $-5.9$ and 180.8\,s. Only the last pair exceeded the 67.28\,s repeatability band on either clock, and its regeneration arm had an unexplained slow update and save. Exactly-once consumption replicated; a net time reduction did not. Held-out quality was unmeasured.

\paragraph{What the validator can refuse.}
The first H100 update in native OPD consumed all 128 targets scored before a MI350X cut, with a matching digest and no teacher call. Training quality was inconclusive for this lineage. In synchronous veRL, two 64-group batches carried the wrong dataset rows or prompt bindings. The adapter refused both before injection; fresh generation reached a legal update in each case. A native GRPO quality check missed 128 duplicate consumptions. With sample identities recorded, each outstanding sample was consumed exactly once across nine seeds. In CPU replay, native gradient and sampler checks caught 31/32 injected faults versus 25/32 for each digest-based control, but also refused one of ten clean cases. The controls accepted all ten. All missed an advanced device random-number stream.

\subsection{Recovery Quality Across Accelerators}\label{s:eval-coverage}
\begin{table}[t]
\centering\small
\caption{Native recovery under the original criteria and under subsequent route-specific tests. The GRPO passes in the original study used one seed to update 32.}
\label{t:matrix}
\begin{tabular}{@{}lcccc@{}}\toprule
& H100 & MI350X & TPU v7 & \accelx{}\\\midrule
SFT & Pass & Pass & Pass & Pass\\
GRPO & Pass & Pass & Later & Pass\\
OPD & Later & Unscored & No margin & Later\\\bottomrule
\end{tabular}
\end{table}

\input{sections/plot_quality}
Seven of the twelve objective--destination pairs met the original quality criteria (Equation~\ref{eq:nextupdate-admit}, Table~\ref{t:matrix}). SFT passed on all four destinations, including return to H100. Its mean held-out losses on MI350X, TPU~v7 and \accelx{} were within 0.0003 nats per token of uninterrupted training. Three GRPO routes passed at update~32 on one seed each; MI350X used an earlier learner record. No OPD route passed. Three destinations lacked a registered student-quality margin.

Five later, separately registered tests followed individual routes to update~80 (Figure~\ref{fig:eval-quality}). Six GRPO seeds met the $-1$\,pp floor on TPU~v7. Six OPD lineages met the $-1.5$\,pp floor in both directions between H100 and \accelx{}, sharing seeds and H100 references across directions. On MI350X, all six OPD runs completed, but a disagreement over template status prevented quality scoring. The eight-seed GRPO tests passed on \accelx{} ($p=.040$, one-sided) and remained inconclusive on MI350X ($p=.088$ after Holm correction). One SFT return test from \accelx{} classified its small loss increase as harm.

We also tested recovery within veRL on H100. In eight same-seed pairs, one arm trained uninterrupted and the other resumed from the update-8 checkpoint after an interruption at step~9. At update~24, two of four GRPO lineages met both the 2\,pp noninferiority margin and the continued-learning criterion. For OPD, no uninterrupted arm gained the required 2\,pp, and at two seeds neither arm produced a parseable GSM8K answer. These four pairs could not establish continued learning. Across-seed analyses reproduced from the registered scoring rule were inconclusive for both objectives.

\subsection{Moving or Waiting for Capacity}\label{s:eval-placement}
Each placement comparison started from the same cut in both arms of a native OPD run on H100. One arm waited for H100 capacity and the other took an \accelx{} offer. We registered both offer times before each pair and timed each path from preemption notice to the durable commit of update~24 (Equations~\ref{eq:nextupdate-eta} and~\ref{eq:nextupdate-crossover}). We held the victim and recoverable work fixed while varying the offers. In all nine pairs with consumption records for both arms, including one contended pair, the learners reused the same 256 teacher responses without rescoring before their first commits.

\begin{table}[t]\centering\small
\caption{Equation~\ref{eq:nextupdate-crossover} evaluated on the eight
scored pairs (native OPD, milestone: durable update~24). The forecast is the
head start minus 125.010\,s, the extra post-grant time profiled for the
\accelx path. Positive values favor moving, and values within
$\pm$30\,s are ties.}
\label{t:placement}
\setlength{\tabcolsep}{4.5pt}
\begin{tabular}{@{}rrrrrl@{}}
\toprule
\multicolumn{2}{@{}c}{Offer at (s)} & Head start & \multicolumn{2}{c}{Saved by moving (s)} & \\
\cmidrule(r){1-2}\cmidrule(lr){4-5}
\accelx & H100 & (s) & Forecast & Measured & Class\\
\midrule
64$^{\dagger}$ & 144 & 80 & $-45.010$ & $-38.443$ & Wait\\
113 & 201 & 88 & $-37.010$ & $-44.007$ & Wait\\
96 & 231 & 135 & $+9.990$ & $+8.715$ & Tie\\
102$^{\dagger}$ & 243 & 141 & $+15.990$ & $+17.344$ & Tie\\
120 & 304 & 184 & $+58.990$ & $+52.521$ & Move\\
89$^{\dagger}$ & 278 & 189 & $+63.990$ & $+62.607$ & Move\\
67 & 296 & 229 & $+103.990$ & $+104.126$ & Move\\
54$^{\dagger}$ & 294 & 240 & $+114.990$ & $+114.960$ & Move\\
\bottomrule
\multicolumn{6}{@{}l}{\footnotesize $^{\dagger}$ Second \accelx host.}
\end{tabular}
\end{table}
\input{sections/plot_placement}
The forecast added 125.010\,s after grant for \accelx{}. With a 240\,s head start it predicted a 115.0\,s reduction and moving saved 115.0\,s. At 80\,s it favored waiting by 45.0\,s and waiting saved 38.4\,s. With registered offers the forecast classified all eight scored pairs: four move, two wait and two ties (Table~\ref{t:placement}, Figure~\ref{fig:eval-placement}). Of ten planned pairs, one encountered contention and one did not finish. A separate fit placed the crossover head start at 130.001\,s.

For its online decisions, the selector assumed H100 would return at 400\,s and moved in all eight pairs, including both that waiting won. Moving also occupied 208--228 \accelx{} device-seconds, compared with 91--98 H100 GPU-seconds at home.

\paragraph{When staging dominates.}
The prospective MI350X restart in \S\ref{s:eval-sizing} needed a launch retry, and uploading its 7.15\,GB cut took 299.1\,s outside the warm clock. On a cold H100-to-TPU handoff, the relay accounted for 2,288 of 2,801\,s from eviction to first commit. We separately tested the case in which inputs were already staged: in three 300\,s SFT trials we cut at update~160 and withheld H100 for the first 150\,s. Moving to MI350X completed 48 new updates in each trial, compared with 16 by waiting.

\subsection{Goodput and Recovery Sizing}\label{s:eval-sizing}
\input{sections/eval_rates}
\input{sections/plot_sizing}
\begin{table}[t]\centering\small
\caption{Warm training rate after a restart or fresh start (committed label tokens/s). $R_w$ is the destination rate divided by the H100 home rate (Equation~\ref{eq:nextupdate-parity}). Each restart uses its own same-cut home reference.}
\label{t:gb-rate-classification}
\setlength{\tabcolsep}{2.5pt}
\begin{tabular*}{\columnwidth}{@{}l@{\extracolsep{\fill}}rrr@{}}
\toprule
Allocation or dataset & Dest. & Home & $R_w$\\
\midrule
\multicolumn{4}{@{}l}{\textit{0.6B GSM8K SFT, checkpoint restart}}\\
1 H100 $\to$ 1 MI350X & 7,081.21 & 3,387.23 & 2.091\\
2 H100 $\to$ 1 MI350X & 7,978.53 & 4,468.30 & 1.786\\
2 H100 $\to$ 2 MI350X & 3,248.52 & 4,468.30 & 0.727\\
\multicolumn{4}{@{}l}{\textit{4B SFT, one GB200 against one H100, fresh starts}}\\
OpenMathInstruct-2 & 4,237.74 & 2,842.47 & 1.491\\
GSM8K & 1,602.55 & 1,856.04 & 0.863\\
\bottomrule
\end{tabular*}
\end{table}
For a job displaced from one H100 at update~64, the sizing policy selected one MI350X before the allocation request. The worker launched it manually (\S\ref{s:impl-goodput-placement}). Over updates~67--128, the two restarts committed the same 241,113 label tokens in 34.05\,s on MI350X and 71.18\,s on H100. The resulting $2.09\times$ warm rate cleared parity, below the $2.50\times$ calibration estimate (Table~\ref{t:gb-rate-classification}). Uploading the checkpoint took a further 299.1\,s outside this window. Five earlier same-cut pairs also cleared parity (Figure~\ref{fig:eval-sizing}).

A second job resumed from a checkpoint taken on two H100s at update~24. Calibration put both MI350X allocations above parity, and the policy selected one card before the restart results were opened. That allocation delivered $1.79\times$ the home rate. Two MI350Xs on a different worker delivered $0.73\times$, below their $1.31\times$ prediction. Fixed-one made the same choice as NextUpdate. Fixed-two missed parity on this job. Both allocations committed every update, and neither had a held-out quality measurement.

The same one-GB200 offer cleared the rate threshold on one 4B SFT dataset and missed it on another. On fresh starts, GB200 delivered $1.491$ times the H100 rate on OpenMathInstruct-2 and $0.863$ on GSM8K. Both devices processed equal token counts within each pair. The workload-specific rule correctly admitted only the first offer. A pooled calibration ($1.175$) would have admitted both. The test used one new lineage per dataset. The two rules were scored without dispatching a job.

Table~\ref{t:workload-rates} gives the rate of the entire allocation, including two MI350X hosts at 4B. Eight A100s delivered $0.59$ of the eight-H100 SFT rate at 8B; at 32B we tested local optimizer continuity on MI350X. The TPU veRL rows compare eight asynchronous FP32 chips with four synchronous BF16 H100s and measure timing only.

\subsection{Scheduling Under Contention}\label{s:eval-sched}
\subsubsection{Victim Selection}
\input{sections/eval_victim}
In the online veRL GRPO comparison, NextUpdate and the phase-and-age greedy selector shared a recovery engine. Both picked the same victim in the first two layouts, and their summed times to milestone fell within the noise band (Table~\ref{t:eval-victim}). We then used a layout designed to make the selectors disagree. They chose different victims in one of two runs. About 1,650 job-s shifted between the two candidates, leaving little change in the sum. Both readings of the truncated observation fell within the noise band. Both policies missed the urgent deadline.

An earlier native H100 GRPO collision illustrates the confound. Forcing the phase-and-age victim added 231.6 job-s and both urgent deadlines were met, but the victims received different recovery actions. With the victim fixed, carry saved 166.1 job-s over rollback, close to the 171.0 job-s mean gap in five disagreement blocks. That gap cannot isolate victim selection. Three quality-gated foreign comparisons also tied.

\subsubsection{Tradeoff of Allowing One More Interruption}
\input{sections/eval_cap}
When the second urgent job arrived, one ordinary job had already used one interruption under its cap. A cap of one therefore protected the running job. With a cap of three, the scheduler could stop it to make room. We ran the comparison twice on one H100 host. Allowing the stop brought the urgent job's first update forward by 84.8\,s on average, enough to meet its 90\,s deadline in both rounds. It missed the deadline both times under a cap of one (Table~\ref{t:eviction-limit}). The three ordinary jobs together took an additional 240.8 job-s on average. Each round's increase fell within its noise band, and both caps completed the same number of jobs.

\paragraph{A cross-family burst.}
Finally, we compared the complete system with native restore plus a placement script in a three-job SFT burst with a constructed H100 wait. NextUpdate moved one job to prestaged \accelx{} and the baseline kept all three on H100. The moved job reached its milestone in 943.0 versus 1,414.6\,s. Total time fell from 5,126.8 to 4,506.8 job-s (12.1\%). All six endpoints qualified, and the urgent job committed at 11.2\,s in both arms. The placement script would also have chosen the foreign pool if offered remote restore. This comparison measures the benefit of making that path available to the system.

%% file: sections/eval_transfer.tex
\begin{table}[t]
\centering\small
\caption{Checkpoint transfer times. The upload includes read-back; the
relay ends at a running TPU pod. Local GPU pairs use NVLink via NVSwitch,
and host memory uses PCIe Gen5 $\times$16. Neither local path has a measured
checkpoint-copy rate.}
\label{t:eval-transfer}
\setlength{\tabcolsep}{3pt}
\begin{tabular*}{\columnwidth}{@{}l@{\extracolsep{\fill}}rrr@{}}
\toprule
Transfer path & GB & Seconds & MB/s\\
\midrule
H100 host $\to$ Manifold & 7.15 & 125 & 57.2\\
Manifold $\to$ MI350X & 48.27 & 515 & 93.7\\
H100 host $\to$ GKE TPU pod & 7.15 & 2,288 & 3.13\\
\bottomrule
\end{tabular*}
\end{table}

%% file: sections/plot_frontier.tex
\begin{figure}[t]
\centering
\includegraphics[width=\columnwidth]{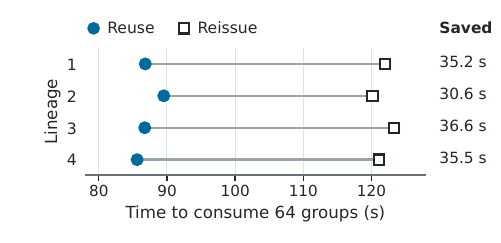}
\caption{Restart to the commit that consumed all 64 outstanding groups in OpenRLHF. Each paired run used two H100s per arm. Numbers at right are seconds saved by reuse. Identical-arm repeats differed by 0.23 and 0.76\,s.}
\label{fig:eval-frontier}
\end{figure}

%% file: sections/plot_quality.tex
\begin{figure}[t]
\centering
\includegraphics[width=\columnwidth]{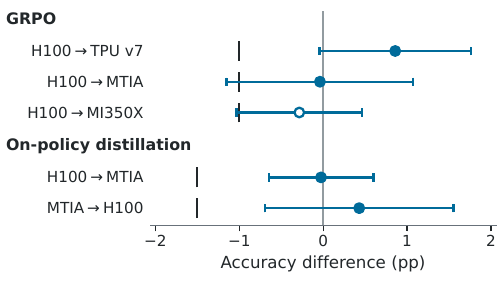}
\caption{Held-out GSM8K accuracy at update~80 relative to uninterrupted H100 training; bars are two-sided 95\% intervals. Ticks mark the registered floors. Filled points passed the route-specific test; the open point was inconclusive.}
\label{fig:eval-quality}
\end{figure}

%% file: sections/plot_placement.tex
\begin{figure}[t]
\centering
\includegraphics[width=\columnwidth]{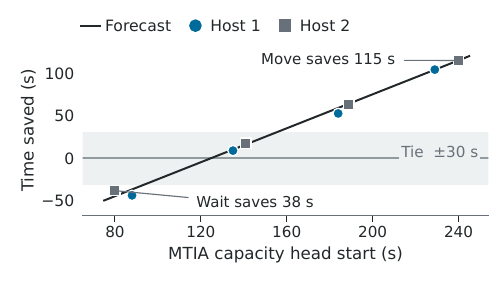}
\caption{Time to durable update~24 saved by moving from H100 to \accelx. Positive values favor moving. Each marker is a physical pair at a controlled head start. The line is the frozen forecast and the shaded band is the registered tie region.}
\label{fig:eval-placement}
\end{figure}

%% file: sections/eval_rates.tex
\begin{table}[t]
\centering\footnotesize
\caption{Warm training rate divided by the corresponding H100 rate.
SFT counts label tokens per second; GRPO counts completed graded groups
per second. Device counts apply to the entire allocation.}
\label{t:workload-rates}
\setlength{\tabcolsep}{1.5pt}
\begin{tabular*}{\columnwidth}{@{}l@{\extracolsep{\fill}}rrrr@{}}
\toprule
\multicolumn{5}{@{}l}{\textit{SFT: one destination device vs.\ one H100}}\\
Model and data & A100 & GB200 & MI350X & \accelx{}\\
\midrule
0.6B GSM8K & 0.60 & 0.60 & 1.97 & ---\\
4B GSM8K & --- & 0.85 & 1.93 & 0.27\\
4B OpenMathInstruct-2 & --- & 1.50 & 1.94--1.96 & 0.34\\
4B SWE-Gym & --- & --- & 1.76--1.78 & 0.31\\
\midrule
\multicolumn{5}{@{}l}{\textit{Ratios for larger allocations, GSM8K}}\\
\multicolumn{2}{@{}l}{Model and objective} &
\multicolumn{2}{l}{Destination / home} & Rate ratio\\
\multicolumn{2}{@{}l}{8B SFT} & \multicolumn{2}{l}{8 A100 / 8 H100} & 0.59\\
\multicolumn{2}{@{}l}{0.6B veRL GRPO} & \multicolumn{2}{l}{8 TPU / 4 H100} & 1.68, 1.95\\
\multicolumn{2}{@{}l}{4B veRL GRPO} & \multicolumn{2}{l}{8 TPU / 4 H100} & 3.14, 2.91\\
\bottomrule
\end{tabular*}
\end{table}

%% file: sections/plot_sizing.tex
\begin{figure}[t]
\centering
\includegraphics[width=\columnwidth]{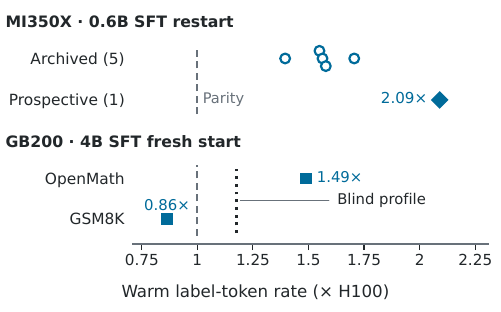}
\caption{Warm rate relative to one H100. Top: five archived and one prospective same-checkpoint MI350X restarts on 0.6B GSM8K SFT. Bottom: 4B SFT fresh starts on GB200 with OpenMathInstruct-2 (OpenMath) and GSM8K. The pooled workload estimate exceeds parity for both datasets; GSM8K falls below it.}
\label{fig:eval-sizing}
\end{figure}

%% file: sections/eval_victim.tex
\begin{table}[t]
\centering\footnotesize
\caption{Summed milestone times on H100, comparator minus NextUpdate
(job-s). The forced experiment changed the victim and subsequent recovery
action. Only the online comparisons let both selectors choose.}
\label{t:eval-victim}
\setlength{\tabcolsep}{1.5pt}
\begin{tabular*}{\columnwidth}{@{}l@{\extracolsep{\fill}}rr@{}}
\toprule
Intervention & Difference & Registered band\\
\midrule
Forced phase/age victim & $+231.6$ & $\pm65.5$\\
Same victim, carry vs.\ rollback & $+166.1$ & $\pm65.5$\\
Online greedy vs.\ NextUpdate & & \\
\quad Same choice in two layouts & $-10.6, +11.1$ & $\pm65.3$\\
\quad Disagreed in one of two runs & $+20.1^{a}$ & $\pm80.3$\\
\bottomrule
\end{tabular*}
\par\raggedright\footnotesize
$^{a}$Accounting for the truncated final observation gave $-41.4$ job-s.
\end{table}

%% file: sections/eval_cap.tex
\begin{table}[t]
\centering\small
\caption{Raising the interruption cap from one to three in two rounds on
one H100 host. First-update times are for the second urgent job. The
endpoint sum covers the three ordinary jobs. Deltas are cap three minus
cap one.}
\label{t:eviction-limit}
\setlength{\tabcolsep}{3pt}
\begin{tabular*}{\columnwidth}{@{}l@{\extracolsep{\fill}}rrr@{}}
\toprule
& \multicolumn{2}{c}{Urgent first update (s)}
& Ordinary sum\\
\cmidrule(lr){2-3}
& Cap 1 & Cap 3 & $\Delta$ (job-s)\\
\midrule
Round 1 & 92.0 & 10.8 & $+259.0$\\
Round 2 & 100.1 & 11.7 & $+222.6$\\
Mean $\Delta$ & \multicolumn{2}{c}{$-84.8$} & $+240.8$\\
Frozen forecast & \multicolumn{2}{c}{$-93.8$} & $+260.5$\\
\bottomrule
\end{tabular*}
\par\raggedright\footnotesize
The urgent changes exceed the 30\,s tie band. Ordinary sums fall within
their respective bands of 358.6 and 360.2 job-s. Both caps completed
the same number of jobs; durable update~192 was censored throughout.
\end{table}

%% file: sections/limits.tex
\section{Scope and Limitations}
\label{s:limits}

\paragraph{Which jobs and interruptions we cover.}
The repeated quality comparisons across four accelerator families use
a 0.6B model. At 4B and 8B we measured cross-vendor SFT continuation.
At 32B we restored optimizer state locally. In the 35B MoE experiment,
foreign workers continued rollouts and returned the results to an H100
learner. These larger runs leave open the quality of complete training
recovery at those sizes and the requirements for recovering a multi-turn agent's
environment. Belayer addresses the latter by recovering the sandbox together with the model's trajectory~\cite{zhou2026belayer}.

\paragraph{What the validator can establish.}
With notice, a worker can capture progress at eviction. After an abrupt
loss it can recover only records that survived, such as a periodic
checkpoint. Our veRL restart comparisons terminate the relevant
processes. When its client survives, veRL can retain unfinished prefixes
itself. In distillation, a job can regenerate teacher scores if it still
has the pending student inputs and the required teacher. Carrying the
original scores saves that call. In both cases the validator relies on
the producer to record the correct identities. Agreement among a
manifest, a request and a payload cannot reveal a mistake shared by all
three.

\paragraph{When transfer dominates.}
Check-N-Run reduces checkpoint traffic for recommendation models by writing changed embedding rows~\cite{eisenman2022checknrun}. The 32B optimizer checkpoint occupied 393.1\,GB on MI350X. Our full-state
format uses about 12 bytes per parameter. We measured 57--94\,MB/s on
two paths through Manifold and 3--4\,MB/s into TPU pods
(Table~\ref{t:eval-transfer}). The 35B experiment transferred rollout
records and suffixes, a much smaller payload. Equation~\ref{eq:nextupdate-eta}
counts staging still on the path to the next milestone. For a full
checkpoint that delay can consume the entire advantage of an early
offer. We did not measure the resources needed to proactively replicate periodic
checkpoints to alternate pools.

\paragraph{From a controlled offer to a fleet decision.}
The placement experiment varied offer times for the same job and the
same recoverable work. It measures how much sooner an alternate pool
must become available. How much that threshold changes when a learner
can reuse more pending work remains open. Moving also consumed 208--228
\accelx{} device-seconds, compared with 91--98 H100 GPU-seconds for
waiting (\S\ref{s:eval-placement}). Comparing those quantities directly
requires a common weighting of the two device types. Finally, in the cluster windows
we observed, two eligible jobs never contested the same H100 release.
The controlled bursts thus measure urgent latency and time added to
displaced jobs under a known arrival sequence. They leave fleet
throughput under natural contention unmeasured.

%% file: sections/related.tex
\section{Related Work}
\label{s:related}

\paragraph{Checkpointing and heterogeneous recovery.}
MosaicML alternated a single MPT-1B run between NVIDIA A100s and AMD
MI250s by checkpointing every 200 batches~\cite{venigalla2023mosaic}.
Levanter documents a GPU-to-TPU restart that restores the optimizer and
data position~\cite{adams2023levanterhardware}. Universal Checkpointing and
ByteCheckpoint restore sharded tensors under a new parallel layout~\cite{lian2025universal,wan2025bytecheckpoint}.
EasyScale preserves the behavior of data-parallel training as the GPU
count or type changes~\cite{li2023easyscale}. TrainMover uses standby
workers to shorten training interruptions~\cite{lao2026trainmover}. For post-training, the last optimizer update
accounts for only part of the work done before preemption. A teacher
may already have scored a minibatch the student has yet to consume.
NextUpdate records which scores are outstanding and checks their bindings
at the destination. A separate comparison with uninterrupted training
tests whether the recovered job meets its quality target
(\S\ref{s:eval-coverage}).

\paragraph{Recovery in RL post-training.}
RLBoost resumes generation from saved tokens after an instance is
preempted~\cite{wu2026rlboost}. Pacemaker hands off both generated
tokens and their behavior-policy log probabilities when it reclaims
rollout capacity~\cite{qu2026pacemaker}. CadenceRL continues unfinished
trajectories across accelerator types by transferring tokens and
rebuilding the prefix state at the destination. Its experiments keep
the trainer on H800~\cite{li2026cadencerl}. Weave keeps model state in host memory so colocated RL jobs can switch without a cold start~\cite{wu2026weave}. Failures can also occur on the training side. RobustRL isolates failed roles so that rollout
generation can continue during trainer recovery~\cite{chen2026robustrl}.
On restart, the single controller in NeMo RL~0.8.0 restores completed
groups. For unfinished token-capture groups, its default policy keeps
sealed siblings and redispatches the rest~\cite{nvidia2026nemorl}. In our comparisons with
veRL and Miles, we distinguish the responses each version retained from
those its learner actually used after restart. The cross-family GRPO
study follows the same outstanding H100 sampling slots through reuse
or regeneration and checks which responses enter the next MI350X
update (\S\ref{s:eval-consume}).

\paragraph{Post-training consistency.}
A consistent snapshot can include messages still in transit~\cite{chandy1985distributed}. Log-based recovery can also replay events after a checkpoint~\cite{elnozahy2002survey}. MillWheel records a message ID atomically
with the state change it caused so that a retry cannot apply the change
twice~\cite{akidau2013millwheel}. In cross-site pretraining,
Palanciyan et al. grant time-limited claims on data blocks and commit their consumption after
the corresponding checkpoint~\cite{palanciyan2026crossfacility}.
A post-training learner also needs to know whether a record belongs
in the update that will consume it. ReFlow intentionally trains on recent
trajectories more than once~\cite{tian2026reflow}. Our exactly-once check counts
the sampling slots assigned to a particular update. Kiln checks the teacher identity
and execution environment when resuming a settled distillation
candidate~\cite{florenzano2026kiln}. A student can tolerate some policy staleness in asynchronous
distillation~\cite{kang2026asyncopd}. Yu et al. calibrate how much rollout mismatch a model can tolerate before admitting a configuration~\cite{yu2026opdmismatch}. At an interruption, NextUpdate
checks that each pending score belongs to the prefix the teacher scored. GRPO illustrates why a byte-for-byte match can
still leave work for the learner. In both Miles runs, regenerating siblings changed the GRPO
advantages attached to some byte-identical responses. An offline
recalculation matched the recorded advantages for the groups used
after restart (\S\ref{s:eval-consume}).

\paragraph{Heterogeneity-aware scheduling.}\hspace{0pt plus 1em}
Gavel models throughput by job and accelerator type~\cite{narayanan2020gavel}.
Building on Pollux, Sia uses throughput and statistical efficiency to
choose GPU types and counts, down-weighting allocations that require a
restart~\cite{qiao2021pollux,jayaram_subramanya2023sia}.
Sailor compares the throughput and resource requirements of plans that span GPU types and regions~\cite{strati2025sailor}.
Singularity can migrate a running job across regions and resize it on accelerators of one type~\cite{shukla2022singularity}. SpotGPU
estimates the impact of evicting a job from its GPU count and the time
since its last checkpoint~\cite{li2026spotgpu}. After a preemption on AWS, SkyPilot resumed the job on GCP while
the single-region baseline waited for local capacity~\cite{yang2023skypilot}. NextUpdate lets the scheduler query how much
of a candidate victim's work a given destination could reuse. When a
pool offers capacity, the scheduler revisits that estimate and can
require the allocation to sustain the source job's warm training rate
(\S\ref{s:eval-sizing}). The destination worker checks pending
records against the learner's request before use. With a shared recovery
engine, the online NextUpdate and phase-and-age greedy selectors tied on
summed time to milestone (\S\ref{s:eval-sched}).

%% file: sections/conclusion.tex
\section{Conclusion}
\label{s:conclusion}

At each OpenRLHF restart on H100, 64 rollout groups were complete
and still waiting for the learner. Reusing them brought the commit
that consumed the last group forward by 34.5\,s on average across four
pairs, compared with regenerating them on the same engine. On the
H100-to-MI350X route, the learner accounted for every outstanding
sample exactly once with either policy. Once staging was included,
only one of three timing differences exceeded the noise band. Even in
that pair, the regeneration arm had an unusually slow update and
checkpoint save that we could not explain.

For placement, NextUpdate needs both the work remaining on each path
and the time the job will wait for devices. In the distillation
study, both paths could reuse the same teacher targets. We varied only
when capacity became available.
Moving to \accelx{} with a 240\,s head start reached update~24 about
115\,s sooner. When the head start was only 80\,s, waiting for H100
reached the same update about 38\,s sooner.

%% file: appendix.tex

\setcounter{table}{0}
\renewcommand{\thetable}{S\arabic{table}}
\renewcommand{\theHtable}{supp.\arabic{table}}

\renewcommand{\topfraction}{0.95}
\renewcommand{\dbltopfraction}{0.85}
\renewcommand{\bottomfraction}{0.6}
\renewcommand{\textfraction}{0.05}
\renewcommand{\floatpagefraction}{0.75}
\renewcommand{\dblfloatpagefraction}{0.75}
\setcounter{topnumber}{4}
\setcounter{dbltopnumber}{4}
\setcounter{bottomnumber}{2}
\setcounter{totalnumber}{6}
\makeatletter
\setlength{\@fptop}{0pt}\setlength{\@dblfptop}{0pt}     
\setlength{\@fpsep}{18pt}\setlength{\@dblfpsep}{18pt}
\makeatother

\newcommand{\nextupdateAppRow}[3]{%
  \ref{#1} & \nameref*{#1} & \pageref{#1} & \ref{#2}--\ref{#3}\\}
\twocolumn[{%
  {\huge\sffamily Appendix\par}
  \vspace{.9em}
  \renewcommand{\arraystretch}{1.12}%
  \begin{tabular*}{\textwidth}{@{}l@{\hspace{1em}}l@{\extracolsep{\fill}}rc@{}}
    \toprule
    \multicolumn{2}{@{}l}{\textbf{Section}} & \textbf{Page} & \textbf{Tables}\\
    \midrule
    \nextupdateAppRow{app:records}{t:supp-setup}{t:supp-consumed}
    \nextupdateAppRow{app:data}{t:moe-continuation}{t:cross-family-equal-work}
    \nextupdateAppRow{app:framework-controls}{t:supp-live-gates}{t:supp-rule-replay}
    \nextupdateAppRow{app:additional-device-controls}{t:early-directed-transfers}{t:placement-physical-controls}
    \nextupdateAppRow{app:scale-inventory}{t:scale-gsm-all}{t:scale-admission-followup}
    \bottomrule
  \end{tabular*}\par
  \vspace{1.2em}
}]
\input{supp/records}
\input{supp/data_tables}
\input{supp/scale_windows}
\Needspace{13\baselineskip}
\section{Framework Validation Controls}
\label{app:framework-controls}
\input{supp/framework_extra}
\input{supp/experiments_extra}
\flushcolsend
\input{supp/scale_extra}

%% file: supp/records.tex
\section{Setup, Coverage, and Consumption Records}
\label{app:records}

The tables use measured hardware results (M), diagnostic measurements or replay (D), and simulation (S) where applicable. For each comparison the caption identifies the unit of observation, baseline and endpoint.

\paragraph{Finding a result.}
For the original twelve-cell protocol and the later route-specific quality tests, see Tables~\ref{t:supp-matrix} and~\ref{t:quality-intervals}.
For partial rollouts, start with Tables~\ref{t:supp-consumed} and~\ref{t:sibling-reuse}. Tables~\ref{t:frontier-times} and~\ref{t:cross-family-equal-work} give the paired same-engine timings for H100 and MI350X, respectively.
The 35B routes and their negative controls appear in Tables~\ref{t:moe-continuation} and~\ref{t:additional-routing-controls}.
For the scheduling interventions, Tables~\ref{t:placement-pairs}--\ref{t:burst} give the timing forecast, chosen victim, interruption cap and burst outcomes. Table~\ref{t:recovery-rate-pairs} gives the same-checkpoint sizing pairs. Section~\ref{app:scale-inventory} lists the broader workload and device profiles, including timing-only sweeps.

\subsection{Setup, Releases, and Clocks}
\label{app:setup}

Times in Table~\ref{t:supp-experiments} are not comparable across rows, because each
experiment starts its clock at a different event.
The one handoff we timed end to end shows why the origin matters.
Moving an SFT job from H100 to TPU~v7 took 2,800.8\,s from eviction to the first update, and
2,288\,s of that was the copy of the 7.15\,GB checkpoint into the TPU pool after the eviction.

\begin{table*}[t]\centering\footnotesize\setlength{\tabcolsep}{4pt}
\caption{Accelerator pools, launch paths, and software releases. Labels: M measured, D
diagnostic.}
\label{t:supp-setup}
\begin{tabular}{@{}L{0.10\textwidth}L{0.28\textwidth}L{0.56\textwidth}@{}}
\toprule
\multicolumn{3}{@{}l}{\textbf{(a) Pools}}\\
Pool & Hardware & Launch path\\ \midrule
H100 & 8 GPUs; 2$\times$ EPYC 9654 host &
  No scheduler for H100 jobs: local processes, with device groups held in a reservation
  ledger and GPUs shared with other users. The host runs the Slurm controller and is not a
  compute node.\\
A100 & 8$\times$ A100-SXM4-80GB in a VM &
  Slurm partition; batch jobs of at most 290\,s, chained for longer runs. Pull-mode workers
  in earlier runs.\\
GB200 & 2 GPUs; Grace (aarch64) host & Slurm partition; same job limit.\\
MI350X & Two hosts, 8 cards each &
  Slurm partition, submitted from the H100 host, or a reserved worker. The prospective
  restart and the paired rollout-reuse tests used reserved workers.\\
\accelx & 8 MTIA Iris devices on 4 cards &
  Workers pull task files from \checkpointstore. A Slurm partition also exists.\\
TPU~v7 & 2x2x1 slices (4 chips) on GKE &
  Kueue admits JobSet workloads. Earlier runs used LeaderWorkerSet with a separate queue.\\
\bottomrule
\end{tabular}\\[6pt]
\begin{tabular}{@{}L{0.13\textwidth}L{0.36\textwidth}L{0.40\textwidth}c@{}}
\toprule
\multicolumn{4}{@{}l}{\textbf{(b) Releases}}\\
Stack & Release & Workload settings & \\ \midrule
Native trainer (SFT, GRPO, OPD) & PyTorch 2.11.0, transformers 5.17.0, no vLLM. Student
  Qwen3-0.6B; frozen teacher Qwen3-1.7B &
  GSM8K. GRPO and OPD: 32 prompts $\times$ 8 samples per rollout, two updates of 128, 384 new
  tokens, 80 updates. Evaluation: 1,319 test prompts, greedy & M\\
veRL 0.9.1, GRPO & veRL 0.9.1, vLLM 0.24.0, PyTorch 2.11.0, transformers 5.9.0, Ray
  2.60.1, TransferQueue 0.1.12 &
  2 H100. 64 prompts $\times$ 5 responses per step, one update per rollout, 8--12 steps.
  Synchronous mode; colocated asynchronous mode for the partial-update cuts. Evaluation:
  fixed 256-item file & M\\
veRL 0.9.1, OPD & Same build. Teacher Qwen3-1.7B on vLLM, top-32 log-probabilities &
  16 prompts $\times$ 1 sample, 9 steps, synchronous mode. No held-out evaluator & M\\
veRL, H100 recovery quality & Qwen3-0.6B student. OPD uses the pinned Qwen3-8B teacher &
  GRPO and OPD, four seeds each, cut before update~9, score at updates~8 and~24 & M\\
Miles, H100 GRPO & Miles v0.2.0 (\texttt{8e419cc}), Qwen3-0.6B, GSM8K.
  Both arms used the same environment; the installed wheel tag differs from the lock file &
  Two checkpoint forks with finished siblings in partial groups; both cut hashes verified. The retry
  changed permissions on debug event files only & M\\
veRL on TPU~v7 & A 0.10 development build with a TPU backend plugin; vLLM 0.33.0 &
  GRPO on two TPU~v7 JobSets (8 chips) with separate asynchronous roles & M\\
35B MoE GRPO & Qwen3.5-35B-A3B; DAPO-Math-Unique-17k; vLLM 0.24 with route capture;
  PyTorch FSDP learner &
  4 H100 for sampling, 4 H100 for learning. 8 prompts $\times$ 8 samples, cut at token 384.
  Suffixes on MI350X (three chunk jobs) or TPU~v7 & M\\
Token journal & vLLM 0.33.0 & One H100, Qwen3-0.6B, GSM8K. No learner & D\\
\bottomrule
\end{tabular}
\end{table*}

The setup records list two teacher revision hashes. Each binding check
refers to the teacher revision recorded for that run.

\begin{table*}[t]\centering\footnotesize\setlength{\tabcolsep}{4pt}
\caption{Interruption boundary, state movement, and clock for each experiment. Every transfer
was checked by SHA-256. Each experiment has its own clock origin. Labels as in
Table~\ref{t:supp-setup}; S simulation.}
\label{t:supp-experiments}
\begin{tabular}{@{}L{0.14\textwidth}L{0.28\textwidth}L{0.21\textwidth}L{0.26\textwidth}c@{}}
\toprule
Experiment & Interruption boundary, notice & State movement & Clock & \\ \midrule
Coverage study (SFT, GRPO, OPD) & Planned cuts at committed updates; OPD cuts between
  minibatches (H100 update 21, MI350X update 33) & 7.15\,GB capsule through Manifold
  to a worker on each host; to TPU pods by relay &
  Quality endpoints. One timed SFT handoff: 2,800.8\,s from eviction to first update on
  TPU~v7 & M\\
Six-lineage OPD, H100 $\leftrightarrow$ \accelx & Forward: each seed's H100 update-21
  capsule, between minibatches. Return: \accelx update-32 capsule, after commit &
  Manifold & None; accuracy at update 80 & M\\
veRL synchronous GRPO & After the rollout is drawn, before the learner consumes it;
  notice-driven stop; fresh processes & Local & Notice to first commit and to step 9 & M\\
veRL asynchronous GRPO & No notice. Restart from the periodic checkpoint (every step) with
  the queue snapshot; cuts at steps 5 and 3 & Local &
  Driver start to commit; the step-5 arms ran in different windows & M\\
veRL OPD & Notice-driven stop before step 5 with 16 scored samples pending & Local &
  Notice to first commit; arms unmatched, no timing claim & M\\
Native OPD, MI350X $\to$ H100 & Planned cut between minibatches at update 33 & Capsule
  fetch, 7.15\,GB & None & M\\
35B partial rollout & Rollout-worker loss: source engines killed after the capsule was
  acknowledged (lead time 10.9\,s). No-notice proxy: truncated capsule & MI350X suffix
  return: 22\,s to publish the bundle, 26.27\,s for learner-side CPU import and mapping.
  Weights to TPU pods by relay (hours) or pod to pod
  (17--21\,s) & Wall time per commit; no matched stock arm & M\\
Placement pairs (move to \accelx or wait for H100) & Fixed victim preempted on H100;
  capsule at update 21 between minibatches &
  Victim checkpoints staged before the trial (35.77\,GB per round); 35.76 and 28.61\,GB moved
  after trial start & Time to durable update~24; the separate route quality study scored update~80. Offer times registered
  before any run. Tie rule 30\,s. \accelx rows are recorded in whole seconds & M\\
Three-job burst & One urgent job preempts SFT jobs on H100; the home wait is constructed,
  with idle H100s held outside the pool & Inputs prestaged at the destination &
  Sum of durable milestone times from the common origin & M\\
Victim-choice comparisons, native & Urgent SFT preempts native GRPO victims on H100; one
  stratum on H100/\accelx without an urgent job & Local; H100/\accelx &
  Urgent first update from arrival (target 90\,s); sum of capped times to milestone & M\\
Selector comparison, veRL & An urgent arrival collides with running veRL GRPO jobs on H100
  and each selector picks the victim; one block is blinded & Local &
  Summed job time per block & M\\
Eviction-limit rounds & The second urgent arrival found a job with one modeled interruption already recorded. A cap of three allowed one physical stop; a cap of one protected it. Worlds swapped in round two &
  Local, one host & Second urgent job's time to first update (target 90\,s); sum of the
  three ordinary jobs' observed endpoints & M\\
Worker resume tasks & Resume of an H100 0.6B capsule & Manifold &
  Worker claim to first update; network before the claim excluded & M\\
Queue replay & Synthetic fixtures & None & Simulated time, horizon 14,400\,s & S\\
\bottomrule
\end{tabular}
\end{table*}

\subsection{Coverage by Objective and Destination}
\label{app:coverage}

Table~\ref{t:supp-matrix} separates the gate frozen for the coverage study from route
evidence gathered outside it.
Two rows qualify the strict count.
GRPO to MI350X is a strict pass on single-seed records to update 32, while an eight-seed
test to update 80 was inconclusive ($-0.284$ points, $p=0.088$ after Holm correction).
On-policy distillation to MI350X has no quality estimate, because a frozen post-run check excluded all six
completed lineages from quality scoring.

\begin{table*}[t]\centering\footnotesize\setlength{\tabcolsep}{4pt}
\caption{Coverage by objective and destination family (Qwen3-0.6B, GSM8K). Column 2 is the gate
frozen for the coverage study: a pair is strict only with a decisive qualifying endpoint and all
required checks. Column 3 lists route evidence from outside that study. Column 4 is the
direction back to H100; an empty cell means that the direction was not evaluated. SFT entries
are held-out loss differences in nats per token at update 192 against the same-seed
uninterrupted H100 run (margin $\pm0.0026$, 90\% intervals). GRPO and OPD entries are accuracy
differences in percentage points on 1,319 test questions per seed (95\% intervals). Strict
total: 7 of 12. Under criteria adopted later: 10 of 12.}
\label{t:supp-matrix}
\begin{tabular}{@{}L{0.10\textwidth}L{0.24\textwidth}L{0.33\textwidth}L{0.26\textwidth}@{}}
\toprule
Pair & Frozen strict gate & Evidence outside the coverage study & Return to H100\\
\midrule
SFT $\to$ H100 & Pass & &
  Via GB200: 3 seeds, $-0.00041$ [$-0.00176$, $+0.00094$], equivalent. Via A100: 3 seeds,
  $-0.00002$ [$-0.00286$, $+0.00282$], inconclusive\\
SFT $\to$ MI350X & Pass & Stay: 3 seeds, $-0.00001$ [$-0.00224$, $+0.00221$], equivalent;
  5 seeds, $-0.00019$ [$-0.00095$, $+0.00058$], equivalent &
  3 seeds, $+0.00051$ [$-0.00184$, $+0.00285$], inconclusive; 5 seeds, $-0.00010$
  [$-0.00090$, $+0.00069$], equivalent\\
SFT $\to$ TPU~v7 & Pass & Stay: 3 seeds, $+0.00018$ [$-0.00190$, $+0.00226$], equivalent &
  3 seeds, $+0.00043$ [$-0.00196$, $+0.00282$], inconclusive\\
SFT $\to$ \accelx & Pass & Stay: 3 seeds, $-0.00087$ [$-0.00279$, $+0.00104$],
  inconclusive; 8 seeds, $+0.00026$ [$-0.00011$, $+0.00064$], equivalent &
  3 seeds, $-0.00020$ [$-0.00459$, $+0.00419$], inconclusive; 8 seeds, $+0.00032$
  [$+0.00001$, $+0.00062$], registered label ``harm'' (excludes zero, inside the margin)\\
\midrule
GRPO $\to$ H100 & Pass on a return leg: MI350X updates 28--30 $\to$ H100 updates 31--32,
  1 seed, noninferior at update 32 & &
  Same study, longer endpoint: MI350X update 32 $\to$ H100 update 80, 3 seeds, one run
  each, all inconclusive\\
GRPO $\to$ MI350X & Pass from earlier MI350X learner records and zero-update H100 reloads &
  Eight-seed test, H100 update 21 $\to$ MI350X update 80: $-0.284$ [$-1.034$, $+0.465$],
  floor $-1.0$, inconclusive after Holm correction over three arms ($p=0.088$) & \\
GRPO $\to$ TPU~v7 & Not passed: no aggregate result when the study closed &
  Six seeds, update 80: $+0.859$ [$-0.043$, $+1.762$], floor $-1.0$, noninferior under the
  later one-point rule & \\
GRPO $\to$ \accelx & Pass after an extension: cut at H100 update 27, \accelx to
  update 32, 1 seed, 2 runs, noninferior &
  Eight seeds, update 21 $\to$ update 80: $-0.038$ [$-1.151$, $+1.075$], floor $-1.0$,
  noninferior (one-sided $p=0.040$) & \\
\midrule
OPD $\to$ H100 & Not passed: MI350X update 33 $\to$ H100 updates 34--80, 1 seed,
  inconclusive &
  Six lineages, \accelx update-32 capsule $\to$ H100 updates 33--80: $+0.430$ [$-0.693$,
  $+1.552$], floor $-1.5$, met & This cell is the return leg. It shares seeds and H100
  references with the forward leg\\
OPD $\to$ MI350X & Not passed &
  H100 update 21 $\to$ MI350X update 80: all six lineages completed. The post-run checker expected
  \texttt{NOTE} and the writer returned \texttt{PASS}. None entered quality scoring & \\
OPD $\to$ TPU~v7 & Not passed: H100 update 21 $\to$ TPU updates 22 and 32, 1 seed,
  inconclusive at both & & \\
OPD $\to$ \accelx & Not passed: H100 update 21 $\to$ \accelx update 32, 1 seed,
  2 runs, inconclusive &
  Six lineages, H100 update-21 capsule between minibatches $\to$ \accelx update 80:
  $-0.025$ [$-0.649$, $+0.599$], floor $-1.5$, met & See OPD $\to$ H100\\
\bottomrule
\end{tabular}
\end{table*}

\paragraph{Same-family veRL quality after restart.}
Each of eight H100 pairs restored Qwen3-0.6B from update~8 after a cut
before the update-9 commit. All passed the seven integrity checks. The
evaluator joined 1,319 GSM8K questions by content at updates~8 and~24.
The table reports gain from the cut in uninterrupted (U) and restarted
(R) training and their paired endpoint difference ($d=R-U$, percentage
points, 95\% paired McNemar interval). The endpoint verdict (E) uses
a $-2$\,pp margin. Continued learning (L) also requires at least a
$+2$\,pp gain in U. NI denotes noninferior and I denotes inconclusive.

\begin{center}
\footnotesize\setlength{\tabcolsep}{2.8pt}
\begin{tabular}{@{}lrrrcc@{}}
\toprule
Seed & U gain & R gain & $d$ [95\% interval] & E & L\\
\midrule
\multicolumn{6}{@{}l}{\emph{GRPO}}\\
42 & $+25.78$ & $+26.00$ & $+0.23\;[-1.73,+2.18]$ & NI & NI\\
43 & $+25.78$ & $+22.29$ & $-3.49\;[-5.46,-1.51]$ & I & I\\
44 & $+25.55$ & $+24.34$ & $-1.21\;[-3.23,+0.80]$ & I & I\\
45 & $+22.14$ & $+24.87$ & $+2.73\;[+0.67,+4.79]$ & NI & NI\\
\midrule
\multicolumn{6}{@{}l}{\emph{On-policy distillation}}\\
42 & $-8.19$ & $-7.43$ & $+0.76\;[-1.10,+2.61]$ & NI & I\\
43 & $0$ & $0$ & $0$ (no discordance) & NI$^a$ & I\\
44 & $-12.43$ & $-1.74$ & $+10.69\;[+8.58,+12.80]$ & NI & I\\
45 & $0$ & $0$ & $0$ (no discordance) & NI$^a$ & I\\
\bottomrule
\end{tabular}
\end{center}
$^a$The scorer returned NI. A post-run check found no answer with the
required \texttt{\#\#\#\#} marker in either arm at either generation length:
all 1,319 answers scored zero. These pairs are degenerate and give no
evidence of endpoint quality. Both remain in the registered analysis.
For GRPO seed~43, the interval lies below zero but contains the margin.
A read-only reproduction of the prespecified across-seed calculation
gives mean $d=-0.44$\,pp ($95\%$ $t$ interval $[-4.58,+3.71]$) for GRPO
and $+2.86$\,pp ($[-5.46,+11.18]$) for OPD. Both are inconclusive.
These estimates come from the four pair scores per objective. The
original run did not execute the across-seed scorer.

\subsection{What the Learner Consumed}
\label{app:consumed}

Table~\ref{t:supp-consumed} groups restarts by the kind of work that was interrupted.
Keeping an item and training on it are different events.
In the asynchronous veRL restarts, NextUpdate kept 65 of 65 and 42 of 42 finished siblings, and
its first resumed update trained on 28 and 11 of them.
Two earlier controls were insensitive: the 16-row veRL wrong-teacher test separated by
0.093\,nat against a 0.5\,nat floor, and the 35B quality gate passed the swapped-route
control. A separate CPU test used the four H100 OPD lineages above. At every seed,
64/64 rows linked to the declared 8B teacher and 0/64 to a substituted 1.7B teacher,
as required by the identity rule. An independent score check distinguished the
substitution at all four seeds. In seed order 42--45 the median differences
were 0.0019, 0.0039, 0.0050, and 0.0050 (all within 0.10). The respective 95th
percentiles were 2.8341, 2.9564, 2.9568, and 2.8120 (all above 1.0). In each lineage
0/64 rows fell within the 0.10-nat row bound (62 required). A separately scored
4B control yielded its registered sensitivity verdict at each seed.

\paragraph{Finished siblings in Miles.}
At cuts after updates 5 and 3, the Miles v0.2.0 adapter admitted all
68 and 55 finished siblings before training resumed. Stock kept none.
The frozen observer counted a sibling as retained if its fields and
advantage matched at first use or if it remained pending. Its original
readings are reproduced below. The Field and Adv. columns count
mismatches reported by that observer.

\begin{table}[!htbp]
\centering
\footnotesize\setlength{\tabcolsep}{3pt}
\begin{tabular}{@{}lrrrrr@{}}
\toprule
Arm & First OK & Pending & Field & Adv. & Regen.\\
\midrule
\multicolumn{6}{@{}l}{\emph{Finished siblings in partial groups}}\\
Cut 5, stock & 0 & 0 & 0 & 0 & 68\\
Cut 5, NextUpdate & 14 & 10 & 25 & 19 & 0\\
Cut 3, stock & 0 & 0 & 0 & 0 & 55\\
Cut 3, NextUpdate & 13 & 9 & 18 & 15 & 0\\
\midrule
\multicolumn{6}{@{}l}{\emph{Responses in complete groups (controls)}}\\
Cut 5, stock & 0 & 0 & 6 & 9 & 0\\
Cut 5, NextUpdate & 0 & 0 & 4 & 11 & 0\\
Cut 3, stock & 0 & 0 & 10 & 20 & 0\\
Cut 3, NextUpdate & 6 & 0 & 12 & 12 & 0\\
\bottomrule
\end{tabular}
\end{table}
The observer read rewards by shard row. This produced 77 apparent
mismatches among carried siblings and a control-loss verdict at both
cuts. A corrected post-run CPU replay cleared all 77 flags and found
the complete-group controls preserved (15/15 in each arm at the first
cut and 30/30 in each at the second). It matched the payload bytes of
58/58 and 44/44 consumed responses for which native rows fell within
the source observation window. Two more responses at the second cut
fell beyond that window. Thus the frozen retained counts (14+10 and 13+9) and the replay's byte matches (58 and 44)
answer different questions. The first resumed checkpoints still contained
10 and 9 unused siblings. We found no later learner receipt for those 19.

Regenerating other responses in the same group changed their rewards.
As a result, 19/58 and 15/44 matched responses received different
advantages from their native counterparts. Their training advantages
agreed within $10^{-6}$ with Miles' normalization over the actual
resumed group. This comparison measures changes to the training
signal at the cut. The two held-out comparisons below do not isolate
the quality effect of that change.

Each NextUpdate arm refused all six injected misbinding controls before
training. Saving the capsule took 56.687 and 45.012\,ms, and admission
took 72.615 and 66.910\,ms. Restart-to-commit times for stock and
NextUpdate were 121.1 and 122.2\,s at the first cut, and 121.4 and
120.1\,s at the second. Held-out GSM8K scores out of 256 were 102 and
99 at the first cut, and 92 and 96 at the second, one pair per cut.

\paragraph{Complete groups awaiting training in OpenRLHF.}
We forked a hashed OpenRLHF v0.11.2 checkpoint of Qwen3-0.6B
(seed 1207) with 64 complete groups still awaiting the learner. Each
arm used an H100 for the learner and another for generation. Stock
skipped all 64 groups. The adapter stored 599,295 extra bytes for the
nonempty cut and admitted the 64 in 27\,ms. The table gives counts at
update~12 with 32 groups per update. The frozen Adam-step probe read
zero and counted only the first windows. The post-run correction also
counted a window when the digest of the learner parameters changed.

\begin{center}
\footnotesize\setlength{\tabcolsep}{4pt}
\begin{tabular}{@{}lcrr@{}}
\toprule
Arm & Quantity & Frozen & Corrected\\
\midrule
Stock & Originals trained & 0/64 & 0/64\\
Reuse & Originals trained & 32/64 & 64/64\\
Reissue & Groups regenerated & 32/64 & 64/64\\
Drained control & Verdict & Non-tie & Tie\\
\bottomrule
\end{tabular}
\end{center}
Reuse beat stock on original groups consumed under both scorers, with
zero excess. No groups were outstanding in the drained control. Only the
corrected probe recovered the predicted tie there. The frozen scorer
counted 64 skipped rows in each drained arm and 128 in each nonempty
NextUpdate arm. No rows remained pending at the horizon in any arm.
The later four-lineage timing study used a separate same-engine reissue comparator
(Table~\ref{t:frontier-times}). Neither study measured held-out quality. Two additional shared-memory refusals arose when the runner
left its smoke-test directory in place.

\paragraph{Testing for prior commitment.}
In a preregistered OpenRLHF challenge we replaced one outstanding group with
a group already committed at update~3. Both the manifest and the
reconstructed outstanding set still contained 64 entries. Their identifiers
differed. This set check triggered the adapter's refusal of the whole
batch before consumption. Its prior-commitment check also failed.
The learner skipped the displaced original, did not consume the
duplicate, and committed update~5 after fallback. The 63 genuine
groups also went through fallback. The adapter made the live decision.
A separate CPU scoring pass rejected seven other injected controls.

Two unregistered CPU replays tested this failure mode in other
frameworks. The Miles adapter admitted a duplicate also listed as running
in the native state. The asynchronous veRL checker admitted a group
marked committed in a re-pinned listing of previously outstanding work. A simple checker using occurrence and commit records refused
both. These are admission outcomes on constructed records. Neither replay
measured a subsequent learner update. The live OpenRLHF refusal and the
Miles and veRL outcomes use framework-specific implementations.

\begin{table*}[tp]\centering\scriptsize\setlength{\tabcolsep}{3.5pt}\renewcommand{\arraystretch}{0.94}
\caption{What the learner consumed after a restart, by kind of interrupted work. Kept: present
after restore. Consumed: trained on in a committed update. Refused online: stopped before a
commit. After the run: shown only by a post-run audit or control. Stock is the unmodified
trainer. Labels as in Table~\ref{t:supp-setup}.}
\label{t:supp-consumed}
\begin{tabular}{@{}L{0.125\textwidth}L{0.13\textwidth}L{0.17\textwidth}L{0.195\textwidth}L{0.135\textwidth}L{0.14\textwidth}c@{}}
\toprule
Experiment & Work at risk & Kept: stock / NextUpdate & Consumed by the learner & Refused online &
After the run & \\ \midrule
\multicolumn{7}{@{}l}{\emph{Finished responses of a complete rollout}}\\
veRL synchronous GRPO, H100 & 320 responses & 0/320 (16 runs) / 320/320 (12 runs) &
  All runs committed; short quality check 16/16 and 12/12 & Two wrong-binding carries refused;
  a stock step ran & & M\\
Same, debug cache & 320 responses & Median 69 [0, 81] originals (17 runs) &
  17/17 committed with misattributed cached responses for the rest; quality check 17/17.
  One run: 63 correct, 257 misattributed; 116/256 vs.\ 123/256 uninterrupted &
  Nothing refused & Key audit: 251 [239, 320] originals lost & D\\
\multicolumn{7}{@{}l}{\emph{Finished siblings of partial groups}}\\
veRL asynchronous GRPO, restart from checkpoint & 65 siblings in 24 groups (cut after
  update 5); 42 in 17 (after update 3) & 0/65, 0/42 / 65/65, 42/42. Complete groups (145,
  150) kept by both. Sessions reissued: 175 vs.\ 110; 170 vs.\ 128 &
  NextUpdate's first resumed update used 28 of 65 and 11 of 42 kept siblings &
  & Archived checks admitted 24/24 and 17/17 groups and refused both misbindings.
  Decision times unavailable & M\\
\multicolumn{7}{@{}l}{\emph{In-trajectory prefixes}}\\
Same restart, unfinished sessions & 110 and 128 sessions & Lost in both arms; prefixes
  are not in the snapshot & Regenerated & & & M\\
35B MoE GRPO, worker loss, cut at token 384 & 64 trajectories; 24,576 prefix tokens with
  log-probabilities and routes & No stock arm. NextUpdate: 64/64, no prefix token redone.
  Truncated capsule: restart from the boundary for 64/64 &
  H100: each of four commits recorded all 256 source prefix segments once; foreign suffixes linked by manifests & Capsule and intake checks: 64/64 present &
  Quality gate passed; the swapped-route control also passed & M\\
35B, TPU~v7 route check & 1 of 64 trajectories & Kept; 3,712 suffix tokens per arm & No learner
  & & & D\\
vLLM token journal & 256 requests per kill & 256/256 in three kill tests & No learner & &
  Truncation equivalence inconclusive for long outputs & D\\
\multicolumn{7}{@{}l}{\emph{Finished siblings at a Miles restart}}\\
Miles GRPO on H100 & 68 and 55 siblings & Stock: 0 retained. NextUpdate:
  all admitted live; frozen observer retained 24/68 and 22/55 &
  Corrected CPU replay: 58 and 44 consumed payloads matched native &
  Six injected misbindings refused per cut & Pending at the first resumed
  checkpoint: 10 and 9. Two beyond the source horizon at the second cut & M\\
\multicolumn{7}{@{}l}{\emph{Samples pending in an open rollout (native GRPO)}}\\
H100, 30\,s notice, one seed & 128 pending at update 23 & Carry: update 23 and 128 pending.
  Drain to update 24: 0 pending. Rollback to update 16: 7 updates replayed, 1,024 repeated &
  All three match the uninterrupted update-32 parameter and per-item digests & &
  Sensitivity control insensitive; 1 of 12 pairs scored & M\\
Identity intervention, nine seeds & 128 per seed & Identities restored: exactly once, 9/9.
  Without identity: 128 duplicated. Dropped: 128 omitted &
  The duplicate arm still met pooled noninferiority & & Found by the consumption audit & M\\
\multicolumn{7}{@{}l}{\emph{Teacher targets (OPD)}}\\
Native, MI350X update 33 $\to$ H100 & 128 scored, unconsumed responses of 256 & No stock arm.
  NextUpdate: 128/128 & H100 update 34 consumed them; digest equals the MI350X scoring record;
  no teacher re-scoring before the commit; none lost & Admitted as eligible; one binding
  check marked different &
  Quality inconclusive & M\\
Native, rotated targets, six lineages & 128 per lineage & Not applicable & 128 misapplied per
  lineage & \multicolumn{2}{L{0.27\textwidth}}{Binding check counted 128 mismatches per
  lineage. Quality inconclusive. Rescoring reproduced the targets 6/6} & M\\
veRL OPD, H100 & 16 samples with 16 teacher rows & NextUpdate: 16/16; stock not counted &
  Step 5 consumed 16/16; pins and links match & &
  Wrong-teacher separation 0.093 nat against a 0.5-nat floor (registered miss); no held-out
  evaluator & M\\
\bottomrule
\end{tabular}
\end{table*}

%% file: supp/data_tables.tex
\section{Data Behind the Evaluation}
\label{app:data}

These tables report the observations underlying the recovery, quality, placement,
and scheduling comparisons in the evaluation. Each caption identifies the workload,
comparison, endpoint and unit of observation.

\begin{table*}[t]\centering\small
\caption{Unfinished responses continued on another accelerator family. Workload: 35B MoE GRPO
on DAPO-Math-Unique-17k. One H100 rollout lineage was cut at response token 384 in each of 64
responses (eight groups of eight, 24,576 prefix tokens). An MI350X or a TPU~v7 rollout worker
generated the suffixes from the saved prefixes, and one learner on four H100s committed one
update per arm. Top: responses continued and distinct source prefix segments recorded at each commit.
The 256 distinct (sequence, segment) keys had 201 distinct content hashes.
The foreign suffix files were linked to the learner runs by preserved manifests;
the commit receipts contain no suffix digest. On TPU, the receipt input digest disagreed with the fixed-policy pre-reward record; the discrepancy is unresolved.
Bottom: paired held-out outcomes on 512 problems with four samples each, at two evaluation
generation lengths. The fixed policy carried saved expert routes for all eight groups and the group-wise
policy for one. A control with swapped expert routes also passed the registered quality gate at
this cut.}
\label{t:moe-continuation}
\begin{tabular}{@{}lcc@{}}
\toprule
Destination & Responses & Source prefix segments\\
rollout worker & continued & per commit\\
\midrule
AMD MI350X & 64/64 & 256/256\\
Google TPU~v7 & 64/64 & 256/256\\
\bottomrule
\end{tabular}\\[5pt]
{\setlength{\tabcolsep}{4pt}%
\begin{tabular}{@{}L{0.50\columnwidth}cc@{}}
\toprule
 & \multicolumn{2}{c}{Held-out generation length}\\
\cmidrule(l){2-3}
Comparison & 1,024 tokens & 4,096 tokens\\
\midrule
Always carry routes vs.\ group-wise selection, MI350X suffix & Tie & Inconclusive\\
Always carry routes vs.\ group-wise selection, TPU~v7 suffix & Tie & Tie\\
Group-wise selection, TPU~v7 suffix vs.\ MI350X suffix & Tie & Loss (TPU~v7)\\
\bottomrule
\end{tabular}}
\end{table*}

\begin{table*}[t]\centering\small
\caption{Original finished responses of incomplete GRPO groups after a durable restart.
Workload: Qwen3-0.6B GRPO on GSM8K, H100, veRL~0.9.1 colocated asynchronous mode. Stock restore
and NextUpdate start from the same saved cut, with one training seed per cut. ``Held'' is
counted right after the first resumed update. Both paths also kept the responses of complete
groups (145 after update~5, 150 after update~3). In the stock arm after update~5, 48 original
slots were regenerated and 17 discarded; after update~3, 42 were regenerated. The first
NextUpdate attempt after update~5 failed before its commit.}
\label{t:sibling-reuse}
\setlength{\tabcolsep}{4pt}
\begin{tabular}{@{}lrrrrr@{}}
\toprule
Recovery path & Available & Kept & Used & Held & Sessions\\
 & & & in first & & redis-\\
 & & & update & & patched\\
\midrule
\multicolumn{6}{@{}l}{\emph{Restart after update 5}}\\
Stock restore & 65 & 0 & 0 & 0 & 175\\
NextUpdate & 65 & 65 & 28 & 37 & 110\\
\multicolumn{6}{@{}l}{\emph{Restart after update 3}}\\
Stock restore & 42 & 0 & 0 & 0 & 170\\
NextUpdate & 42 & 42 & 11 & 31 & 128\\
\bottomrule
\end{tabular}
\end{table*}

\begin{table*}[t]\centering\small
\caption{Held-out GSM8K accuracy at update~80 after recovery on another accelerator family,
relative to the uninterrupted H100 run with the same seed (1,319 questions per seed).
Differences and 95\% intervals are in percentage points. Both distillation directions use the
same six lineages and H100 references. The last two rows are eight-seed tests.}
\label{t:quality-intervals}
\begin{adjustbox}{max width=\linewidth}\begin{tabular}{@{}llrrcrl@{}}
\toprule
Objective & Route & Seeds & Difference & 95\% interval & Floor & Registered result\\
\midrule
GRPO & H100 $\to$ TPU~v7 & 6 & $+0.859$ & $[-0.043,\,+1.762]$ & $-1.0$ & Noninferior\\
Distillation & H100 $\to$ \accelx & 6 & $-0.025$ & $[-0.649,\,+0.599]$ & $-1.5$ & Noninferior to the floor\\
Distillation & \accelx $\to$ H100 & 6 & $+0.430$ & $[-0.693,\,+1.552]$ & $-1.5$ & Noninferior to the floor\\
GRPO & H100 $\to$ \accelx & 8 & $-0.038$ & $[-1.151,\,+1.075]$ & $-1.0$ & One-sided test passed, $p=0.040$\\
GRPO & H100 $\to$ MI350X & 8 & $-0.284$ & $[-1.034,\,+0.465]$ & $-1.0$ & Inconclusive after Holm correction, $p=0.088$\\
\bottomrule
\end{tabular}\end{adjustbox}
\end{table*}

\begin{table*}[t]\centering\small
\caption{Training rate of one MI350X relative to one H100 after a cut at update~160. Workload:
native SFT, Qwen3-0.6B on GSM8K, three seeds listed in the same order in every row. Warm
segments give the MI350X update rate over the H100 update rate. Windows give H100 equivalents
delivered over a constructed recovery window in which the home H100 was unavailable for half
of the window and inputs were prestaged on MI350X. The mean of the three seed means over the
warm segments is 1.4985 (95\% interval over seeds $[1.3298,\,1.6672]$). At 300\,s, moving
reached update 208 and waiting 176 on all three seeds; at 900\,s, moving reached 336, 336 and
320 and waiting 256. Device time reserved at the destination was not recorded.}
\label{t:warm-rate}
\begin{tabular}{@{}lrrr@{}}
\toprule
Measurement & Seed 1 & Seed 2 & Seed 3\\
\midrule
First warm segment & 1.5085 & 1.5176 & 1.4884\\
Second warm segment & 1.6185 & 1.4904 & 1.3676\\
300\,s recovery window & 0.5309 & 0.5444 & 0.5535$^{a}$\\
900\,s recovery window & 0.6692 & 0.6480 & 0.5816\\
\bottomrule
\multicolumn{4}{@{}l}{\footnotesize $^{a}$ Passed the wider band check only.}
\end{tabular}
\end{table*}

\begin{table*}[t]\centering\small
\caption{Moving a preempted job to \accelx or waiting for H100. Workload: native
sampled-token on-policy distillation, the same victim within each pair, controlled H100 and
\accelx offers. Endpoint: time from notice to durable update~24. The head start is the time
by which \accelx capacity arrived before H100. Differences are the waiting time minus the
moving time, so a positive value means that moving finished earlier. The forecast was frozen on
the drawn offer schedule. Registered tie band: $\pm$30\,s. Eight of ten planned pairs were
scored. The eight frozen predictions subtract 125.010\,s from the destination head start. A separate fit gives a crossover head start of 130.001\,s; the measured
route differences have medians of 128.882\,s and 124.348\,s on the two hosts.}
\label{t:placement-pairs}
\begin{tabular}{@{}lrrrrr@{}}
\toprule
\accelx host & \accelx offer (s) & H100 offer (s) & Head start (s) & Frozen forecast (s) & Measured (s)\\
\midrule
First  & 113 & 201 & 88  & $-37.010$  & $-44.007$\\
First  & 96  & 231 & 135 & $+9.990$   & $+8.715$\\
First  & 120 & 304 & 184 & $+58.990$  & $+52.521$\\
First  & 67  & 296 & 229 & $+103.990$ & $+104.126$\\
Second & 64  & 144 & 80  & $-45.010$  & $-38.443$\\
Second & 102 & 243 & 141 & $+15.990$  & $+17.344$\\
Second & 89  & 278 & 189 & $+63.990$  & $+62.607$\\
Second & 54  & 294 & 240 & $+114.990$ & $+114.960$\\
\bottomrule
\end{tabular}
\end{table*}

\begin{table*}[t]\centering\small
\caption{Victim choice under controlled contention. Each value is the comparator minus
NextUpdate in summed, capped job-seconds to the study's milestones, so a positive value means
that the NextUpdate configuration finished sooner. Each row is read against its own noise band;
values inside the band are ties. The native +231.589 job-s comparison forced the alternative
victim and changed the downstream recovery action. The $\pm65.471$ job-s band is the
registered band for that stratum. In the blinded veRL block the selectors disagreed in one of two
runs. Its primary reading is 3,520.0 job-s for the greedy selector against 3,499.9 for
NextUpdate, and its second reading covers a final metric record that the stop truncated in both
arms (quality checks passed for all six roles). Its band was carried over from earlier
asynchronous runs.}
\label{t:victim-choice}
\begin{adjustbox}{max width=\linewidth}\begin{tabular}{@{}L{0.31\textwidth}L{0.32\textwidth}rL{0.20\textwidth}@{}}
\toprule
Comparison & Differences (job-s) & Band (job-s) & Design\\
\midrule
\multicolumn{4}{@{}l}{\emph{Native GRPO on H100}}\\
Different victims, carry vs.\ rollback & $+103.028$, $+258.502$, $+117.991$, $+222.373$, $+152.963$ & $\pm65.471$ & Five blocks, one repeated condition\\
Same victim, carry vs.\ rollback & $+166.139$ & $\pm65.471$ & Recovery action changed with the victim fixed\\
Comparator forced to evict the phase/age choice & $+231.589$ & $\pm65.471$ & One block; recovery actions differ; both urgent first updates within 90\,s\\
Under load, different victims, both rolled back & $-16.454$ & $\pm65.471$ & Tie\\
Under load, same victim, progress carried in both arms & $+52.488$ & $\pm65.471$ & Tie\\
\multicolumn{4}{@{}l}{\emph{H100 with \accelx as the alternate, quality-gated comparisons}}\\
Different victims & $+22.045$, $+26.413$, $+29.978$ & $\pm30$ & Three ties\\
\multicolumn{4}{@{}l}{\emph{veRL~0.9.1 GRPO on H100, selectors run online}}\\
Selectors chose the same victim & $-10.609$, $+11.122$ & $\pm65.3$ & Two cut layouts on one lineage; both ties\\
Selectors disagreed in one of two runs (blinded block) & $+20.1$ (primary reading), $-41.4$ (second reading) & $\pm80.3$ & One block; tie on both readings; about 1,650 job-s moved between the two candidate jobs ($-1{,}633$ and $+1{,}666$)\\
\bottomrule
\end{tabular}\end{adjustbox}
\end{table*}

\begin{table*}[t]\centering\small
\caption{Raising the eviction limit from one to three per job. Two rounds on one host with the
arms swapped between rounds. At the second urgent arrival, one modeled interruption
had already been counted for the candidate. Cap one protected it. Cap three allowed one
physical stop in each round.
All home legs were verified and all jobs finished and passed their quality checks. Time
to durable update~192 was censored in every arm. The sum uses the observed endpoints
of the three ordinary jobs. Both paired sums fell inside their tie bands (358.6 and
360.2 job-s in rounds 1 and 2), as forecast (260.5 job-s within 363.7). Both urgent
first-update differences exceeded their 30\,s tie band. All urgent jobs met the 600\,s target.}
\label{t:eviction-limit-full}
\begin{tabular}{@{}L{0.40\textwidth}rrrr@{}}
\toprule
Measure (limit 3 minus limit 1) & Round 1 & Round 2 & Mean & Forecast\\
\midrule
Second urgent job, time to first update (s) & $-81.2$ (10.8 vs.\ 92.0) & $-88.4$ (11.7 vs.\ 100.1) & $-84.8$ & $-93.8$\\
Three ordinary jobs, summed endpoint time (job-s) & $+259.0$ & $+222.6$ & $+240.8$ & $+260.5$\\
Jobs with two recorded interruptions & 1 vs.\ 0 & 1 vs.\ 0 & & \\
Difference in jobs finished in the window & 0 & 0 & 0 & 0\\
Urgent jobs that missed the 90\,s target & 0 vs.\ 1 & 0 vs.\ 1 & & \\
\bottomrule
\end{tabular}
\end{table*}

\begin{table*}[t]\centering\small
\caption{Three ordinary SFT jobs under a controlled burst. Each value is the elapsed time
from the common origin to a durable, quality-verified milestone. The H100 wait was
constructed and the \accelx input was prestaged. The comparator used native restore with a
thin placement script. Its decision record would have selected the foreign pool had that
pool been offered. One pair of runs; all six endpoints qualified.}
\label{t:burst}
\setlength{\tabcolsep}{4pt}
\begin{tabular}{@{}L{0.47\columnwidth}rr@{}}
\toprule
Ordinary training job & Native restore & NextUpdate\\
 & and script (s) & (s)\\
\midrule
Displaced job that NextUpdate moved to \accelx & 1,414.6 & 943.0\\
Displaced job resumed on H100 in both arms & 1,842.8 & 1,822.7\\
Job already waiting for H100 & 1,869.4 & 1,741.1\\
\midrule
Sum of the three times (job-s) & 5,126.8 & 4,506.8\\
Time to the last milestone (s) & 1,869.4 & 1,822.7\\
\bottomrule
\end{tabular}
\end{table*}

\begin{table*}[t]\centering\small
\caption{Checkpoint transfers and what each clock includes. Payloads are in decimal GB and
rates in decimal MB/s over the named interval only. The three transfers have different
endpoints and payloads. In the SFT handoff to TPU~v7 the pod was already warm; eviction at
update~160 to the first new commit at update~161 took 2,800.8\,s, with four chips held and one
training. Pod provisioning is outside that clock.}
\label{t:transfer}
\setlength{\tabcolsep}{4pt}
\begin{tabular}{@{}L{0.28\columnwidth}rrrL{0.24\columnwidth}@{}}
\toprule
Path & Payload & Interval & Rate & Clock covers\\
 & (GB) & (s) & (MB/s) & \\
\midrule
H100 host to Manifold & 7.153 & 125 & $\approx$57 & Upload of five files and verification\\
GB200 checkpoint via Manifold to MI350X & 48.270 & 515 & 93.73 & Retrieval of nine pieces at the destination\\
H100 staging host into an existing TPU~v7 pod & 7.153 & 2,288 & 3.13 & Wall time of the cross-cloud relay\\
\bottomrule
\end{tabular}
\end{table*}

\begin{table*}[t]\centering\small
\caption{Throughput of veRL GRPO on GSM8K, in completed graded groups per second over the whole
allocation. The TPU~v7 job held eight chips in two slices with separate asynchronous roles.
The H100 reference used four GPUs synchronously. Precision and software stacks also differ.
The last column divides by all held chips or GPUs. Four TPU executions are shown; the fourth
row is a sensitivity check.}
\label{t:verl-tpu}
\setlength{\tabcolsep}{4pt}
\begin{tabular}{@{}lrrrr@{}}
\toprule
Qwen3 size, & TPU~v7 & H100 & Gang & Per held\\
training seed & groups/s & groups/s & ratio & device\\
\midrule
0.6B, seed 42 & 2.937756 & 1.752422 & 1.6764 & 0.8382\\
0.6B, seed 43 & 3.265825 & 1.671600 & 1.9537 & 0.9769\\
4B, seed 42 & 3.494170 & 1.112321 & 3.1413 & 1.5707\\
4B, seed 42$^{a}$ & 3.494170 & 1.137200 & 3.0726 & 1.5363\\
4B, seed 43 & 3.283754 & 1.128737 & 2.9092 & 1.4546\\
\bottomrule
\multicolumn{5}{@{}l}{\footnotesize $^{a}$ Same TPU execution, second H100 reference.}
\end{tabular}
\end{table*}

\begin{table*}[t]\centering\small
\caption{Supporting timings by workload and model size. Each row compares the devices named in
its second column on the same workload. Rows with different units or scopes are not comparable
with one another. Ratios are destination over H100.}
\label{t:supporting-timings}
\begin{adjustbox}{max width=\linewidth}\begin{tabular}{@{}L{0.21\textwidth}L{0.17\textwidth}L{0.35\textwidth}L{0.19\textwidth}@{}}
\toprule
Workload & Devices compared & Observation & Scope\\
\midrule
4B SFT, GSM8K & 1 MI350X vs.\ 1 H100 & 3,941.36 vs.\ 2,037.75 label tokens/s, 1.934$\times$ & Matched timing\\
4B SFT, GSM8K & 1 GB200 vs.\ 1 H100 & 1,665.43 vs.\ 1,956.83 label tokens/s, 0.851$\times$ & Matched timing\\
4B SFT, GSM8K & 4 A100s vs.\ 1 H100 & 668.17 vs.\ 1,919.69 label tokens/s, 0.348$\times$ for the whole gang & Matched timing\\
0.6B SFT, OpenMathInstruct-2 & 1 MI350X vs.\ 1 H100 & Warm rates 1.5895$\times$, 1.5925$\times$, 1.5873$\times$ & Diagnostic timings; quality evidence is pooled separately\\
0.6B native GRPO, GSM8K & 1 MI350X vs.\ 1 archived H100 run & 0.7879$\times$ by update time & Diagnostic, short return window\\
0.6B native distillation, GSM8K, 1.7B teacher & 1 MI350X vs.\ 1 archived H100 run & 0.9581$\times$ by update time & Diagnostic\\
4B SFT, OpenMathInstruct-2 & 1 MI350X vs.\ 1 H100 & 1.935$\times$ and 1.959$\times$ in two timings & Timing only\\
4B SFT, SWE-Gym & 1 MI350X vs.\ 1 H100 & 1.759$\times$ and 1.778$\times$ on two destination hosts & Timing only\\
0.6B SFT, GSM8K & 1 destination vs.\ 1 H100 & GB200 2,269.07; A100 2,273.72; MI350X 7,463.59 vs.\ H100 3,794.28 label tokens/s & Matched updates 3--72; rates may include host or launch limits\\
8B SFT, GSM8K & 8 A100s vs.\ 8 H100s & 2,657.59 vs.\ 4,533.01 label tokens/s, $0.586\times$ for the whole gang & Matched updates 3--72, timing only\\
8B native SFT, GSM8K & 3 MI350X vs.\ 3 H100s & Both recovery adapters: $\Delta$NLL $-0.000785$ nat/token against uninterrupted H100 at update~512 & One seed; paired 90\% bootstrap interval $[-0.001140,\,-0.000432]$ over evaluation examples\\
32B SFT, GSM8K & 8 MI350X vs.\ 4 H100s with CPU optimizer offload & 672.3 label tokens/s on MI350X; no ratio & Width and optimizer placement differ\\
\bottomrule
\end{tabular}\end{adjustbox}
\end{table*}

\paragraph{Recovery actions at matched sample frontiers.}
In native GRPO on one H100, three arms restored sequentially from
matched inputs after a process kill. Each reached the first boundary
at which the same sample obligations had been applied and none was
outstanding. The table gives paired time differences in seconds,
mean and 95\% Student $t$ interval over independent source runs within
each cut. Negative values favor payload preservation. Cold runs are
reported separately at each cut.

\begin{center}
\footnotesize\setlength{\tabcolsep}{2pt}
\begin{adjustbox}{max width=\linewidth}\begin{tabular}{@{}lrr@{}}\toprule
Preserve minus & Update 21 ($n=6$) & Update 61 ($n=4$)\\\midrule
Rewind, post-kill & $-26.63$ [$-27.78,-25.48$] & $-27.92$ [$-31.45,-24.39$]\\
Rewind, extra save & $-26.58$ [$-27.79,-25.37$] & $-27.83$ [$-31.18,-24.47$]\\
Full, post-kill & $+2.02$ [$+1.60,+2.44$] & $+2.22$ [$-3.02,+7.46$]\\
Full, extra save & $-10.44$ [$-12.14,-8.74$] & $-12.00$ [$-17.82,-6.18$]\\
Full, all saves & $+2.58$ [$+1.28,+3.89$] & $+1.52$ [$-3.35,+6.39$]\\
\bottomrule\end{tabular}\end{adjustbox}
\end{center}
Full denotes the full queue snapshot. The extra-save convention counts the payload save toward preservation, the
queue-inclusive save toward the full snapshot, and no extra save toward rewind. Counting all
inputs additionally adds the boundary checkpoint to preservation and
rewind. At update~21, mean interruption-to-frontier times were 20.92\,s
for preservation, 47.55\,s for rewind, and 18.91\,s for the full snapshot.
The rewind path took 23.28\,s to generate and 3.45\,s to score. The
preservation path loaded the buffered payload in 0.02\,s. The comparison
tests recovery actions for native GRPO on H100.

%% file: supp/scale_windows.tex
\begin{table*}[t]\centering\small
\caption{Matching the 4B SFT denominator to the destination's timed
updates. Each rate is label tokens per second on one device. The two MI350X
rates in a row are from two hosts. Only the uncontended H100 reference is
used. Precision was unrecorded in these SFT rate receipts.}
\label{t:sft-rate-windows}
\setlength{\tabcolsep}{4pt}
\begin{tabular}{@{}llrrr@{}}
\toprule
Training set & Destination & Updates & Destination rate & H100 rate\\
\midrule
GSM8K & MI350X & 3--72 & 3,941.36 & 2,037.75\\
      & GB200 & 3--32 & 1,665.43 & 1,956.83\\
      & \accelx{} & 3--72 & 543.21 (repeat 541.24) & 2,037.75\\
OpenMathInstruct-2 & MI350X & 3--27 & 5,583.50 and 5,650.10 & 2,884.88\\
      & GB200 & 3--27 & 4,341.40 & 2,884.88\\
      & \accelx{} & 3--72 & 1,011.34 (repeat 1,011.91) & 2,985.80\\
SWE-Gym demonstrations & MI350X & 3--21 & 1,727.33 and 1,746.43 & 982.24\\
      & \accelx{} & 3--72 & 308.61 & 1,000.96\\
\bottomrule
\end{tabular}
\end{table*}

\paragraph{Scope of the timing comparisons.}
The GRPO allocation rates in Table~\ref{t:verl-tpu} use a TPU FP32 run
with separate asynchronous roles and an H100 BF16 run with synchronous
roles. Each ratio characterizes those software configurations and device
counts together. We measured no held-out quality endpoint for these
timings. The eight-device A100/H100 SFT comparison and the 32B result
with different optimizer placements appear in Table~\ref{t:supporting-timings}.

\paragraph{Additional workload coverage.}
Native 0.6B SFT on SNLI ran a TPU restore and cold replay; both quality
comparisons were inconclusive at the registered 0.00178 nat/token margin.
SWE-Gym demonstrations supplied SFT sequences, while its prompts also
supplied an on-policy distillation rate study with 0.6B and 4B students.
The proposed SWE-Gym GRPO rate measurement stopped at the grader check.
Other RL mechanism probes used RLVR-IFEval and TRL. The TRL study had two
counted events on 1.7B GSM8K and zero eligible events in six 0.6B Dolly
attempts. MATH-500 served as a held-out diagnostic for a separate
quantization comparison. The 14B dense SFT attempts assessed fit;
32B yielded local optimizer continuation.

\paragraph{Local interconnect and pod transfers.}
The H100 host connected its GPUs by fourth-generation NVLink through
NVSwitch and host memory by PCIe Gen5 $\times$16. Device status reported
18 links per GPU at 26.562 GB/s each. The 478.1 GB/s sum is a link
specification; the checkpoint experiments did not measure GPU-to-GPU or
GPU-to-host copy bandwidth. The three end-to-end checkpoint transfer
clocks are in Table~\ref{t:transfer}. Within one GKE cluster, seven
already-running sibling JobSets each copied 71.93 GB from another pod in
17.1--21.3 s (3.4--4.2 GB/s). The subsequent checksums took about
3.6 minutes. A separate hub-to-slice setup delivered 135--142 MB/s per
pull.

\begin{table*}[t]\centering\small
\caption{Time from restart to the update-6 commit that consumed the last of 64 outstanding groups. Each paired OpenRLHF run used two H100s per arm and the same checkpoint and engine. Reissue withheld the saved payload. Every group was consumed exactly once. Stock skipped the outstanding groups and serves as a correctness baseline. The last three columns are a post-run timing decomposition.}
\label{t:frontier-times}
\setlength{\tabcolsep}{5pt}
\begin{tabular}{@{}lrrrrrr@{}}\toprule
Lineage & Reissue (s) & Reuse (s) & Saved (s) & Tokens reissued & Extra generation (s) & Residual (s)\\\midrule
1 & 122.049 & 86.824 & 35.225 & 13,135 & 32.226 & $+2.999$\\
2 & 120.172 & 89.539 & 30.633 & 12,640 & 32.528 & $-1.895$\\
3 & 123.302 & 86.741 & 36.561 & 12,270 & 32.755 & $+3.806$\\
4 & 121.111 & 85.621 & 35.490 & 13,471 & 34.810 & $+0.680$\\
\midrule
Mean & 121.659 & 87.181 & 34.477 & & 33.080 & $+1.397$\\
\bottomrule\end{tabular}
\par\raggedright\footnotesize
Identical-arm timing differences were 0.761 and 0.226\,s. The independent reader reproduced all 375 checked fields to rounding. The result files stored the update-6 commit time. Later inspection identified distinct update-6 commit IDs in all twelve paired and repeat arms. In one reuse arm the optimizer record preceded the commit time by 4\,ms, and its parameter digest matched all 32 sample records from that update. This study had no held-out quality endpoint.
\end{table*}

\begin{table*}[t]\centering\small
\caption{Warm rate after a same-checkpoint restart of Qwen3-0.6B on GSM8K. Each pair compares one H100 and one MI350X at updates 67--128. The two arms commit the same number of labeled tokens in each row. The five archived allocations were assigned manually. For the prospective pair the pinned decision selected one MI350X before a manual allocation
request. After a failed launch the worker resumed from the update-64 cut.
Uploading its 7.15\,GB took 299.1\,s outside the warm clock. Fixed-one
selected the same allocation; no two-MI350X alternative was measured in this pair.}
\label{t:recovery-rate-pairs}
\begin{tabular}{@{}lrrrr@{}}\toprule
Pair & Label tokens & H100 (s) & MI350X (s) & Rate ratio\\\midrule
Archived 1 & 245,754 & 210.03 & 133.08 & 1.578\\
Archived 2 & 246,674 & 203.68 & 145.96 & 1.395\\
Archived 3 & 242,226 & 213.08 & 124.89 & 1.706\\
Archived 4 & 242,180 & 216.55 & 138.51 & 1.563\\
Archived 5 & 244,112 & 205.52 & 132.61 & 1.550\\
Prospective & 241,113 & 71.18 & 34.05 & 2.091\\
\bottomrule\end{tabular}
\end{table*}

\begin{table*}[t]\centering\small
\caption{Native Qwen3-0.6B GRPO on GSM8K. Three H100 jobs were interrupted with
rollout~11 in flight after the update-20 checkpoint. On one MI350X, each job
resumed from that checkpoint and either reused the saved rollout or regenerated it.
All seven arms, including a repeat, consumed the 32 outstanding occurrences exactly once,
16 at update~21 and 16 at update~22.
Positive differences favor reuse.}
\label{t:cross-family-equal-work}
\begin{tabular}{@{}lrr@{}}\toprule
Lineage & Reissue minus reuse, spawn to commit (s) & Including each path's required inputs (s)\\\midrule
1 & $+27.30$ & $+3.90$\\
2 & $+18.01$ & $-5.89$\\
3 & $+257.01$ & $+180.81$\\\bottomrule
\end{tabular}
\end{table*}

The ancestry checker used a SHA-256 match of the capsule bytes across devices.
The restored wrapper used the unchanged builder. Regeneration produced
approximately 51,000--55,000 tokens per arm. The saved payload was about
0.6 MB, but per-object staging added 23--76 seconds. The identical-arm
difference was $-33.64$ seconds, giving a 67.28-second comparison band.
Only lineage 3 cleared the band on both clocks. Its regeneration arm also
took 90 seconds in the update and 101 seconds saving the capsule; the
cause of those delays remains unresolved. The destination runs used one
MI350X, and held-out quality was unmeasured.

%% file: supp/framework_extra.tex
\subsection{Which Checks Governed Reuse?}
\label{app:framework-decisions}
A saved group can pass its file and shape checks and still belong to a
different learner request. Table~\ref{t:supp-live-gates} identifies the
code that decided each challenge and follows the resulting training step.
Table~\ref{t:supp-rule-replay} changes the input records offline to
test which assumptions each decision depends on.

\begin{table*}[t]
\centering\small\renewcommand{\arraystretch}{1.08}
\setlength{\tabcolsep}{3pt}
\caption{Framework-specific decision points on H100. Each synchronous
veRL challenge offered 64 groups of five responses on a restart from
update~4. Both inputs passed the initial capsule checks. A separate
consumption audit verified the fallback commits.}
\label{t:supp-live-gates}
\begin{tabular}{@{}L{.18\textwidth}L{.235\textwidth}L{.25\textwidth}L{.28\textwidth}@{}}
\toprule
Framework and case & Input to the adapter & Decision at restore & Outcome at the learner\\
\midrule
veRL 0.9.1, synchronous; wrong stream
& Data seed 47 supplied the 64 groups for data seed 46. The two sets of row IDs were disjoint.
& The destination compared row multiplicities during the first generate call at step~5 and refused the carry.
& Zero original responses entered the update. Stock generation produced 320 fresh responses for the destination prompts; the run committed updates~5 and~9.\\
veRL 0.9.1, synchronous; permuted bindings
& All 64 row IDs were present. Permutation preserved the row set and changed every prompt-to-row association.
& The multiplicity check passed. Matching each carried prompt digest to the fresh prompt at that row failed.
& Zero originals entered the update. Stock generation produced 320 fresh responses. The original run recorded legal commits at updates~5 and~9.\\
veRL 0.9.1, asynchronous; partial groups
& Cuts after updates~5 and~3 left 24 and 17 incomplete sampling groups.
& Archived adapter decisions admit both clean sets. The refusal controls exercised prompt binding; the archive lacks a gate timestamp relative to the learner.
& At the first resumed updates the learner used 28 and 11 saved siblings, respectively (Table~\ref{t:sibling-reuse}).\\
Miles 0.2.0; partial groups
& Cuts after updates~5 and~3 left 26 and 22 incomplete groups. Each cut also carried six injected controls.
& The adapter logged admission before the first learner step and refused all six controls at each cut, including a relabeled policy version.
& The two valid runs resumed. Payload and advantage comparisons use a separate post-run observer, as detailed in Section~\ref{app:consumed}.\\
OpenRLHF 0.11.2; one duplicate in a complete batch
& The two lists both held 64 IDs; one ID replaced an outstanding group with a group consumed at update~3.
& The adapter's outstanding-ID set check rejected the batch. A prior-commit check also failed. The set check supplied the recorded decision.
& The duplicate never entered the learner. All 63 genuine groups went to fallback, and the job reached a legal update~5. There was no per-item salvage arm.\\
\bottomrule
\end{tabular}
\end{table*}

\begin{table*}[t]
\centering\small\renewcommand{\arraystretch}{1.08}
\setlength{\tabcolsep}{3pt}
\caption{Offline challenges against a reference checker. The reference
checks integrity, producer occurrence (ID, policy version and token digest),
prior commitment and multiplicity. The adapters also have framework-specific
inputs such as the fresh prompt binding or native restored state. A false
admission or refusal here is a checker result on a constructed input,
with no subsequent learner update or measured timing effect.}
\label{t:supp-rule-replay}
\begin{tabular}{@{}L{.17\textwidth}L{.33\textwidth}L{.21\textwidth}L{.235\textwidth}@{}}
\toprule
Implementation & Modification to the saved work & Adapter or frozen checker & Reference checker\\
\midrule
Miles 0.2.0 & Substitute a committed group for an outstanding one; leave the native running-group list unchanged.
& Refused: destination state has no matching running group. & Refused: already committed.\\
Miles 0.2.0 & Make the same substitution and list the group as running in the native state.
& Admitted three committed siblings at the first cut and two at the second. & Refused both inputs.\\
veRL 0.9.1, asynchronous & Change the prompt binding and recompute the stored listing.
& Refused on the reissued prompt binding. & Admitted with no fresh prompt binding to check.\\
veRL 0.9.1, asynchronous & Substitute a committed group for an outstanding one and recompute the listing.
& Admitted the committed group. & Refused on prior commitment.\\
veRL 0.9.1, asynchronous & Relabel the policy version within the allowed range and recompute the listing.
& Admitted the relabeled input. & Also admitted the relabeled input.\\
OpenRLHF 0.11.2 & Challenge content fingerprints on a constructed checkpoint fixture; separately test two modifications leaving the outstanding work intact.
& Detected the fingerprint challenge. Refused the two intact sets, unnecessarily requiring fallback. & Admitted the fingerprint challenge and the two intact sets.\\
\bottomrule
\end{tabular}
\end{table*}

%% file: supp/experiments_extra.tex
\section{Additional Device and Scheduling Controls}
\label{app:additional-device-controls}

\begin{table*}[t]
\centering\small
\caption{Six directly measured, directed SFT transfers. Each seed sets the data order for Qwen3-0.6B on GSM8K. Training moved after update 256 and ran to update 512 with one active device. All arms used the same H100 evaluator. Positive differences mean that the destination did worse: destination minus uninterrupted source for negative log likelihood (nats/token), and source minus destination for exact-match accuracy (percentage points).}
\label{t:early-directed-transfers}
\begin{tabular}{@{}llrrrrrr@{}}
\toprule
& & \multicolumn{3}{c}{Loss difference (nats/token)} & \multicolumn{3}{c}{Exact-match difference (pp)}\\
\cmidrule(lr){3-5}\cmidrule(l){6-8}
Source & Destination & Seed 17 & Seed 29 & Seed 43 & Seed 17 & Seed 29 & Seed 43\\
\midrule
H100 & MI350X & $-.0021$ & $+.0001$ & $-.0001$ & $+1.29$ & $-.68$ & $+1.36$\\
MI350X & H100 & $+.0009$ & $-.0012$ & $-.0002$ & $+.30$ & $-1.36$ & $+.45$\\
H100 & TPU v7 & $-.0012$ & $-.0006$ & $-.0005$ & $+.61$ & $-.30$ & $+1.82$\\
TPU v7 & H100 & $-.0014$ & $-.0005$ & $-.0010$ & $-.23$ & $+1.14$ & $-.68$\\
MI350X & TPU v7 & $.0000$ & $+.0005$ & $.0000$ & $+1.14$ & $-1.74$ & $+.99$\\
TPU v7 & MI350X & $-.0011$ & $-.0010$ & $-.0003$ & $-.15$ & $+.30$ & $+.23$\\
\bottomrule
\end{tabular}
\end{table*}

The imported mathematical state matched the source on all 18 transfers
in Table~\ref{t:early-directed-transfers}. The pilot registered one-sided
margins of 0.01 nats/token and 1 percentage point. All six routes met the
provisional loss criterion; exact match and the joint quality verdict
were inconclusive on each. Six of six local restart controls on each
GPU type matched uninterrupted training bit for bit over the 16-update
control interval. A fresh TPU process also diverged from its own
uninterrupted TPU reference. A separate five-seed study used
workload-specific equivalence margins on GSM8K, SNLI and Dolly. All
12 completed cells passed its corrected loss test, and all ten cells
with a registered accuracy endpoint passed that test. The planned
Dolly-to-TPU cell was incomplete. The two protocols used different
quality criteria.

\begin{table*}[t]
\centering\small
\caption{Additional 35B MoE GRPO quality comparisons after a mid-response cut. All grades used the same H100 evaluator with 512 held-out problems and four sampled answers per problem. The token counts in the grade columns are evaluation generation lengths. Fixed preserves the recorded expert routes; group-wise applies the per-group policy; uninterrupted continues the original H100 rollout. NI denotes noninferior under the registered rule.}
\label{t:additional-routing-controls}
\begin{tabular}{@{}llcll@{}}
\toprule
Suffix or branch & Paired comparison & Cut (tokens) & 1,024-token grade & 4,096-token grade\\\midrule
\multicolumn{5}{@{}l}{\textit{One shared source lineage, same cut and route policy}}\\
MI350X vs.\ H100 & Fixed vs.\ fixed &384&Tie&Tie\\
MI350X vs.\ H100 & Group-wise vs.\ group-wise &384&Tie&NI\\
TPU v7 vs.\ H100 & Fixed vs.\ fixed &384&Tie&Tie\\
TPU v7 vs.\ H100 & Group-wise vs.\ group-wise &384&Tie&Tie\\
TPU v7 vs.\ MI350X & Fixed vs.\ fixed &384&Tie&Tie\\
TPU v7 vs.\ MI350X & Group-wise vs.\ group-wise &384&Tie&Loss for TPU v7\\
\midrule
\multicolumn{5}{@{}l}{\textit{Same source lineage, compared with its uninterrupted H100 rollout}}\\
MI350X & Fixed vs.\ uninterrupted &384&Tie&NI\\
MI350X & Group-wise vs.\ uninterrupted &384&Tie&NI\\
TPU v7 & Fixed vs.\ uninterrupted &384&Tie&Tie\\
TPU v7 & Group-wise vs.\ uninterrupted &384&Tie&Tie\\
H100 & Swapped routes vs.\ uninterrupted &384&Tie&NI\\
H100 & Swapped routes vs.\ uninterrupted &1,024&Tie&Inconclusive\\
\midrule
\multicolumn{5}{@{}l}{\textit{Fixed vs. group-wise on the home accelerator; independent source cohorts at cut 384}}\\
H100, shared source & Fixed vs.\ group-wise &384&Tie&NI\\
H100, second source & Fixed vs.\ group-wise &384&No commit&No commit\\
H100, third source & Fixed vs.\ group-wise &384&Tie&NI\\
H100, fourth source & Fixed vs.\ group-wise &384&Tie&Tie\\
H100, shared source & Fixed vs.\ group-wise &1,024&Tie&Inconclusive\\
\bottomrule
\end{tabular}
\end{table*}

Table~\ref{t:additional-routing-controls} extends
Table~\ref{t:moe-continuation}. At token 384 on the shared source, the
fixed policy carried expert routes for all 64 responses. The group-wise
policy carried eight and used native routes for 56. Both policies
continued the saved token prefixes. In the second home cohort, none of
the eight groups had a reward spread and neither learner committed.
The third and fourth home cohorts used native routes for all 64
responses under the group-wise policy. The foreign continuations used
only the shared source. A separate eight-update H100 comparison
produced eight commits on the native branch and seven on the carry
branch; the sixth carry update had no reward spread. Their paired
4,096-token quality grades were tie at update 1 and inconclusive at
updates 4 and 8. All three 1,024-token grades tied.

\begin{table*}[t]
\centering\small
\caption{Durable SFT work completed within a fixed window after a preemption at update 160. One MI350X had the inputs prestaged. The one-H100 home arm waited through an imposed outage of half the window. The two window lengths reuse the same seeds. Reference rate is the matched H100 rate; an H100-equivalent hour is 3,600 seconds at that rate.}
\label{t:prestage-per-seed}
\begin{tabular}{@{}rrrrrrr@{}}
\toprule
& Window & \multicolumn{2}{c}{Updates past cut} & H100 reference & Window rate & Extra H100-eq time\\
\cmidrule(lr){3-4}
Seed & (s) & Move & Wait & (updates/s) & (H100 equivalents) & over waiting (hours)\\
\midrule
353 &300&48&16&0.30135&0.5309&0.02950\\
359 &300&48&16&0.29390&0.5444&0.03024\\
367 &300&48&16&0.28908&0.5535&0.03075\\
353 &900&176&96&0.29223&0.6692&0.07604\\
359 &900&176&96&0.30178&0.6480&0.07364\\
367 &900&160&96&0.30566&0.5816&0.05816\\
\bottomrule
\end{tabular}
\end{table*}

For each row of Table~\ref{t:prestage-per-seed}, the window rate
equals the move arm's durable updates divided by the reference rate
and window length. Extra equivalent time uses the difference in updates.
All six rows passed the registered quality check; seed 367 at 300 seconds
passed the tolerance-band check only. There was concurrent upload activity
in that trial. The 900-second trial for seed 359 resumed its readout after
a launch error. The records omit reservation time before the offer, so
extra equivalent hours measure delivered training, not allocated
device-hours.

\begin{table*}[t]
\centering\small
\caption{Physical placement controls with constructed home waits. Gains subtract the first policy's elapsed time from its comparator's. Single-job gains are seconds; a sum over ordinary jobs is in job-seconds. Rows with three jobs share their urgent arrival, and each used one seed per job.}
\label{t:placement-physical-controls}
\setlength{\tabcolsep}{4pt}
\begin{tabular}{@{}L{.26\textwidth}rrL{.47\textwidth}@{}}
\toprule
Comparison and endpoint & Forecast & Observed & Conditions and interpretation\\\midrule
Cold TPU v7 move vs.\ H100 wait, one SFT job &
$+3,508.7$ & $+2,997.4$ &
Move took 2,867.1 s and waiting took 5,864.6 s; both passed the quality margin. The recovery-aware policy waited because the route had no adopted evidence at dispatch.\\
Transfer vs.\ no transfer to \accelx{}, moved SFT job &
$+352.1$ & $+372.1$ &
The job's prediction was frozen before dispatch. The three ordinary jobs saved 558.2 job-s in total; their aggregate prediction came from a later replay.\\
Cross-family SFT burst, first world assignment &
$+162.9$ & $+597.7$ &
Three-job sum. The moved job reached the destination earlier than the forecast. Its quality target was defined after this round.\\
Same burst, swapped assignment &
$+162.9$ & $+620.0$ &
Three-job sum. All six endpoints passed the quality target in this round. Baseline and treatment had different access to the foreign pool.\\
Same grant to MI350X, three-job sum &
$+97$ & $+407.1$ raw &
A worker-driver fault accounted for about 305 s; both moved GRPO arms failed screening. These timings do not establish a quality-qualified scheduler gain.\\
\bottomrule
\end{tabular}
\end{table*}

The moves in Table~\ref{t:placement-physical-controls} answer a
different question from the paired fixed-victim forecasts in
Table~\ref{t:placement-pairs}. In the monitored H100 release windows,
none of 54 naturally occurring releases yielded an observed eligible
victim contest. The full sprint counted 179 releases, including those
54, and likewise yielded no observed contest. The controlled collision
experiments provide the victim-choice comparisons.

%% file: supp/scale_extra.tex
\onecolumn
\makeatletter\global\vsize\@colht\global\@colroom\@colht\makeatother
\section{Workload and allocation timing profiles}\label{app:scale-inventory}
For a destination gang of $n_d$ devices with warm rate $G_d$ and a home gang of
$n_h$ H100s with warm rate $G_h$, the whole-allocation rate ratio is $G_d/G_h$.
The rate per held device, in H100 equivalents, is $(G_d/n_d)/(G_h/n_h)$.
We use whole allocations when testing the source-rate requirement. The SFT timing
sweeps count nonmasked label tokens and require five or more warm intervals spanning
at least 30 seconds. Precision was unreported for these SFT sweeps. Dashes denote
an unavailable matched reference or usable result. Rates from two gang sizes alone
cannot establish linear scaling.

\begin{table}[htbp]\centering\small
\caption{SFT timing records on GSM8K. Rates are label tokens/s over the stated updates;
successive attempts in a single cell use the same seed. The sweep used seed 7, except
for the 32B H100 control (seed 17). For the short 8B comparisons, one destination
device is compared with eight H100s.}\label{t:scale-gsm-all}
\begin{adjustbox}{max width=\linewidth}\begin{tabular}{@{}llllll@{}}\toprule
Size & Allocation & Updates & Measured rate(s) & H100 reference & Scope\\\midrule
0.6B & 1 H100 & 3--72 & 3,794.28 & Home & Reference\\
 & 1 GB200 & 3--72 & 2,269.07 & 3,794.28 & $0.598\times$\\
 & 1 A100 & 3--72 & 2,273.72 & 3,794.28 & $0.599\times$\\
 & 1 MI350X & 3--72 & 7,463.59 / 8,240.4 / 7,971.1 & 3,794.28 & First $1.967\times$\\\midrule
4B & 1 H100 & 3--72 & 2,037.75 & Home & Isolated reference\\
 & 1 H100, shared & 3--72 / 3--22 & 2,022.99 / 1,895.48 & --- & Contended\\
 & 4 H100, shared & 3--72 / 3--22 & 5,119.34 / 4,937.29 & --- & Contended\\
 & 1 MI350X & 3--72 & 3,941.36 / 3,877.8 / 3,874.2 & 2,037.75 & First $1.934\times$\\
 & 1 GB200 & 3--32 & 1,665.43 & 1,956.83 & $0.851\times$\\
 & 4 A100 & 3--22 & 668.17 & 1,919.69 (1 GPU) & Gang $0.348\times$\\
 & 1 \accelx{} & 3--72 & 543.21 / 541.24 & 2,037.75 & $0.267/0.266\times$\\
 & 1 \accelx{}, prior attempt & 3--72 & 489.25 & --- & NaN; invalid\\\midrule
8B & 8 H100 & 3--72 & 4,533.01 & Home & Reference\\
 & 8 A100 & 3--72 & 2,657.59 & 4,533.01 & Gang $0.586\times$\\
 & 1 GB200 & 3--14 & 1,509.27 & 4,266.23 (8 GPUs) & Diagnostic\\
 & 1 GB200, same run & 3--16 & 1,553.63 & --- & No matched reference\\
 & 1 MI350X & 3--24 & 2,901.53 / 2,807.9 / 2,794.6 & 4,438.15 (8 GPUs) & Diagnostic\\\midrule
32B & 4 H100, CPU optimizer & 3--8 & 90.5665 & --- & Contended\\
 & 8 MI350X, local resume & 21 intervals & 672.3 & --- & Different layout\\
 & 8 MI350X, earlier run & halted at 24 & --- & --- & No rate\\
\bottomrule\end{tabular}\end{adjustbox}\end{table}

For 0.6B, host or launch overhead may have constrained the runs. At 4B, four H100s
on a shared host reached $4{,}937.29/(4\times1{,}895.48)=0.651$ of four times the
contended one-card rate over updates 3--22. The short 8B H100 references lasted
11.3 and 20.0 seconds. They give diagnostic estimates of 2.83 and 5.23 H100
equivalents per GB200 and MI350X, respectively (whole-allocation ratios 0.354
and 0.654). At 32B the MI350X rate excluded update 14. Different widths and
optimizer placements preclude a matched comparison.

\clearpage
\begin{table}[htbp]\centering\small
\caption{Qwen3-4B SFT on two other datasets, seed 7. Rates and references are
label tokens/s. A and B denote distinct MI350X hosts. OpenMath is
OpenMathInstruct-2; SWE denotes SWE-Gym demonstrations.}\label{t:scale-cross-dataset}
\begin{tabular*}{\linewidth}{@{}l@{\extracolsep{\fill}}lllll@{}}\toprule
Data & Allocation & Updates & Measured rate(s) & H100 reference & Scope\\\midrule
OpenMath & 1 H100 & 3--72 / 3--27 & 2,985.80 / 2,884.88 & Home & Isolated\\
 & 1 H100, shared & 3--72 / 3--27 & 2,968.8 / 2,871.32 & --- & Contended\\
 & 4 H100, shared & 3--72 & 8,606.6 & --- & Contended\\
 & 1 MI350X, A & 3--27 & 5,583.50 / 5,520.7 / 5,580.6 & 2,884.88 & First $1.935\times$\\
 & 1 MI350X, B & 3--27 & 5,650.10 & 2,884.88 & $1.959\times$\\
 & 1 GB200 & 3--27 & 4,341.4 & 2,884.88 & $1.505\times$\\
 & 1 GB200, earlier & 3--11 & 4,064.67 & --- & 26.2 s; diagnostic\\
 & 4 A100 & 3--7 & 1,996.65 & --- & Five intervals, 30.1 s\\
 & 1 \accelx{} & 3--72 & 1,011.34 / 1,011.91 & 2,985.80 & Each $0.339\times$\\\midrule
SWE & 1 H100 & 3--72 / 3--21 & 1,000.96 / 982.24 & Home & Isolated\\
 & 1 H100, shared & 3--72 / 3--21 & 998.3 / 980.09 & --- & Contended\\
 & 4 H100, shared & 3--72 & 3,414.2 & --- & Contended\\
 & 1 MI350X, A & 3--21 & 1,727.33 / 1,729.6 / 1,728.2 & 982.24 & First $1.759\times$\\
 & 1 MI350X, B & 3--21 & 1,746.43 & 982.24 & $1.778\times$\\
 & 1 GB200 & 3--32 & 1,952.2 & --- & No matched window\\
 & 1 GB200, earlier & 3--7 & 1,924.08 & --- & 11.0 s; diagnostic\\
 & 4 A100 & 3 intervals & 666.37 & --- & 18.6 s; diagnostic\\
 & 1 \accelx{} & 3--72 & 308.61 & 1,000.96 & $0.308\times$\\
\bottomrule\end{tabular*}\end{table}

Four H100s on a shared host reached 0.721 (OpenMath) and 0.853 (SWE-Gym)
of four times the isolated one-card reference on updates 3--72. These references
differ from the fresh-start references in Table~\ref{t:scale-admission-followup}.

\begin{table}[htbp]\centering\small
\caption{Recovery-path timing observations. Ratios are destination-to-home
update rates unless stated.}\label{t:scale-historical}
\begin{tabular*}{\linewidth}{@{}ll l@{\extracolsep{\fill}}L{.345\linewidth}@{}}\toprule
Workload and size & Path or condition & Observed ratio & Scope\\\midrule
GSM8K SFT 0.6B & MI350X, first window leg & 1.0210--1.6708 & Six legs, three seeds, three spans under 30 s.\\
 & MI350X, updates 161--192 & 1.6220 / 1.4872 & One seed and repeat; diagnostic.\\
 & MI350X, updates 257--512 & 1.5078 & One seed, 3.4113 vs.\ 2.2625 s/update; endpoint gate passed.\\
 & A100, six legs & 0.3789--0.4299 & Four seeds; no quality gate, four short legs.\\
 & A100, last of two hops & 0.4146--0.4597 & GB200 to H100 to A100, two short legs of one seed.\\
 & GB200, before H100 hop & 0.5147--0.6202 & Three seeds; reciprocal of post-hop H100/GB200 rate.\\
 & TPU v7, four chips held & 4.7128 per active chip & One active chip, 1.1782 per held chip; 15 intervals in 10.65 s.\\
 & \accelx{}, historical & 0.227 & Single run.\\
GSM8K SFT 8B & 3 MI350X / 3 H100 & 0.531 / 0.541 & NextUpdate / native recovery. One seed, different windows, contended H100.\\
\bottomrule\end{tabular*}\end{table}

\clearpage
\begin{table}[htbp]\centering\small
\caption{GRPO and on-policy distillation rates within one H100 platform. Model sizes
refer to the Qwen3 student. GRPO held four H100s and counted graded groups/s over nine
intervals. Distillation used two student and two teacher H100s, an 8B teacher,
and counted samples/s over ten intervals. Two rates in a cell are distinct timing
runs. GRPO's in-run reward is diagnostic. Distillation had no in-run grader.}\label{t:scale-h100-objectives}
\begin{tabular*}{\linewidth}{@{}l@{\extracolsep{\fill}}l l l l L{.265\linewidth}@{}}\toprule
Objective & Data & Student & Seed & Rate(s) & Comparison\\\midrule
GRPO & GSM8K & 0.6B & 42 / 43 & 1.752422 / 1.671600 & Same-seed references\\
 & GSM8K & 4B & 42 / 43 & 1.137200 / 1.128737 & $0.649/0.675\times$ the 0.6B rate\\
 & GSM8K & 8B & --- & 0.86865 & $0.496\times$ the 0.6B rate; contended\\
 & OpenMath & 0.6B & --- & 1.221053 / 1.2630 & First $0.697\times$ GSM8K\\
 & OpenMath & 4B & --- & 0.914508 & $0.804\times$ GSM8K; contended\\
 & SWE & 0.6B / 4B & --- & --- & Grader smoke passed 11/12; no training row\\\midrule
OPD & GSM8K & 0.6B & 42 / 43 & 4.183061 / 3.997352 & Size-comparison references\\
 & GSM8K & 4B & 42 / 43 & 2.848103 / 2.756268 & $0.681/0.690\times$ the 0.6B rate; seed 43 comparison contended\\
 & GSM8K & 4B & 42, repeat & 2.7496 & Contended repeat\\
 & OpenMath & 0.6B & --- & 3.645 / 3.6533 & First $0.871\times$ GSM8K; repeat contended\\
 & OpenMath & 4B & --- & 2.40992 & $0.846\times$ GSM8K; contended\\
 & SWE & 0.6B & --- & 2.425731 & $0.580\times$ GSM8K; contended\\
 & SWE & 4B & --- & 1.782844 & $0.626\times$ GSM8K; contended\\
\bottomrule\end{tabular*}\end{table}

\begin{table}[htbp]\centering\small
\caption{Cross-vendor veRL GRPO timing on GSM8K (Qwen3-0.6B, four MI350Xs and
four H100s). The first three series use the matched seed's H100 reference and
nine warm intervals. Four start-phase repetitions at bottom are listed in run
order, with the per-card ratios reported by the experiment. Equal gang sizes make
the whole-allocation and per-card ratios numerically equal. All observations
are timing-only.}\label{t:scale-mi-verl}
\begin{adjustbox}{max width=\linewidth}\begin{tabular}{@{}llrrrr@{}}\toprule
Series & Seed & MI350X (groups/s) & H100 (groups/s) & Ratio & MI350X warm time (s)\\\midrule
Initial measurements & 42 & 1.761743 & 1.752422 & 1.005319 & 326.949\\
 & 43 & 1.095101 & 1.671600 & 0.655121 & 525.979\\
Repeat & 42 & 1.276033 & 1.752422 & 0.728154 & 451.399\\
 & 43 & 1.130403 & 1.671600 & 0.676240 & 509.553\\
Two further runs per seed & 42 & 0.993213 & 1.752422 & 0.566766 & 579.936\\
 & 43 & 1.084366 & 1.671600 & 0.648699 & 531.186\\
 & 42 & 1.803466 & 1.752422 & 1.029128 & 319.385\\
 & 43 & 1.394980 & 1.671600 & 0.834518 & 412.909\\
\midrule
\multicolumn{4}{@{}l}{Start-phase repetitions (four runs)} &
\multicolumn{2}{r@{}}{1.049364,\quad 1.091680,\quad 0.919832,\quad 0.810723}\\
\bottomrule\end{tabular}\end{adjustbox}\end{table}
In three of the four further runs, a warm actor update took 80.8--106.2 seconds,
whereas the within-run median was 17.2--18.2 seconds. Individual measurements fell on both sides of parity
across repeats. The clock variability limits use of any single coefficient to size
future GRPO allocations.

\clearpage
\begin{table}[htbp]\centering\small
\caption{Additional TPU v7 veRL GRPO timing runs on GSM8K, Qwen3-0.6B.
Each held eight chips across two four-chip slices. All 23 runs completed
12 steps with nine interval-qualified warm intervals. Each row is the range across
the listed seeds, measured against the mean of two four-H100 references
(1.712011 groups/s). Individual seeds here have no matched H100 run.}
\label{t:scale-tpu-reps}
\begin{tabular*}{\linewidth}{@{}l@{\extracolsep{\fill}}rrr@{}}\toprule
Seeds & Runs & TPU graded groups/s & H100 equivalents per held TPU chip\\\midrule
44--46 & 3 & 2.708027--3.196679 & 0.7909--0.9336\\
165--168 & 4 & 2.602143--3.252914 & 0.7600--0.9500\\
425--431 & 7 & 2.660201--3.255580 & 0.7769--0.9508\\
480--485 & 6 & 2.569020--3.313068 & 0.7503--0.9676\\
535--537 & 3 & 2.732552--3.159679 & 0.7981--0.9228\\
\bottomrule\end{tabular*}\end{table}
The TPU used FP32 and separate asynchronous roles. The four-H100 reference used
BF16 and synchronous roles. The reward file also differed for these replicas.
Table~\ref{t:verl-tpu} gives the separate seed-matched 0.6B and 4B comparisons.
These repetitions extend timing coverage without a held-out-quality test.

\begin{table}[htbp]\centering\small
\caption{Prospective test of the workload-specific rate threshold on fresh
Qwen3-4B SFT starts, one GB200 and one H100, one new lineage per dataset.
The rate unit is committed label tokens per warm second. The workload-specific
and pooled (calibration ratio 1.1749) rules were frozen before the results.
The controller issued no device request for this test.}\label{t:scale-admission-followup}
\begin{tabular*}{\linewidth}{@{}l@{\extracolsep{\fill}}lrrrrll@{}}\toprule
Dataset & Updates & Label tokens & GB200 & H100 & Ratio & Keyed & Pooled\\\midrule
OpenMathInstruct-2 & 3--27 & 296,349 & 4,237.74 & 2,842.47 & 1.4909 & Admit & Admit\\
GSM8K & 3--32 & 118,460 & 1,602.55 & 1,856.04 & 0.8634 & Wait & Admit\\
\bottomrule\end{tabular*}\end{table}

Both arms in each row completed the same token count. The first attempt to acquire
the GB200 through the batch system received no grant. These subsequent worker timings
begin at update zero. A 4B GB200 restart from an H100-written checkpoint remains
unmeasured for this comparison.

\paragraph{Two-H100 cut and same-route controls.}
At update~24, the original two-H100 run and its calibration lineage had reached
4,510.01 and 4,419.39 label tokens/s over updates 3--24, both in under 30\,s.
The home restart delivered 4,613.40 tokens/s at updates 27--72, and the repeat
4,607.94 ($R=0.99882$). Neither MI350X allocation received a grant for this cut.
The archived one-H100 cut lacked a two-card reshard. Table~\ref{t:recovery-rate-pairs}
reports a separate prospective one-H100 restart.

After the evidence cutoff, we tested both allocations from a fresh two-H100
checkpoint at update~24 (seed~103, home 4,468.30 label tokens/s). Calibration
predicted $R=2.013$ for one MI350X and $1.311$ for two. The policy selected one
before the restart results were opened. One delivered 7,978.53 label tokens/s
($R=1.7856$), two delivered 3,248.52 ($R=0.7270$), and both committed every update.
Fixed-one matched the policy, while fixed-two missed parity. The configurations
ran on different workers in one lineage, with no destination repeat or quality test.

\paragraph{Cut identity before rate-based admission.}
We copied the two-H100 checkpoint, changed its claimed cursor from update 24
to update 16, and recomputed the manifests. All 20 file checksums matched and the
stock parser accepted the copy. In CPU replay, a rate-only check nominated both
copies. Full admission refused the changed cursor and admitted the original
before any learner consumption. The changed copy never went to a learner. The
two-H100 worker resumed the clean cut and committed updates 25--72. Its registered
warm-rate ratio against the first home restart was 1.00799. Both measurements
describe the same hardware route.

\enlargethispage{3\baselineskip}
\paragraph{Coverage of the original plan.}
Of 54 planned cells, one met its measurement rule at the original audit, three had
partial or diagnostic evidence, six lacked a verified adapter, and 44 had no run.
We report subsequent sweeps, trainers and restarts separately. Repeats, unmatched
references, fresh starts and failed admissions do not add quality-qualified cells.
Only native trainers supplied \accelx{} GRPO and OPD recovery records here.
The sweep reports no Dolly SFT or SNLI GRPO/OPD rates. Section~\ref{app:additional-device-controls}
reports their separate quality pilots. MATH-500 was used only for evaluation and
XSum was excluded from training.